\PassOptionsToPackage{dvipsnames}{xcolor}
\documentclass[a4paper,onecolumn,11pt,unpublished]{quantumarticle}
\pdfoutput=1
\usepackage[utf8]{inputenc}
\usepackage[english]{babel}
\usepackage[T1]{fontenc}
\usepackage{amsmath}
\usepackage{amssymb}
\usepackage{amsthm}
\usepackage[numbers,sort&compress]{natbib}
\usepackage{hyperref}
\usepackage{xurl}
\usepackage{physics}
\usepackage{subcaption}
\usepackage{float}
\usepackage{tikz}
\usetikzlibrary{arrows.meta,positioning,decorations.pathreplacing}
\usepackage[ruled,vlined,linesnumbered]{algorithm2e}
\usepackage{booktabs}
\usepackage{listings}
\usepackage{eurosym}
\usepackage{siunitx}
\usepackage[capitalise,nameinlink]{cleveref}

\title{Provably Fair Disappointment: You Still Didn't Win, but Now You Can Verify It}

\author[1,2]{Iyán Méndez Veiga}
\orcid{0009-0004-8249-4661}
\email{iyan.mendezveiga@hslu.ch}
\affil[1]{Lucerne University of Applied Sciences and Arts, 6343 Rotkreuz, Switzerland}
\affil[2]{Institute for Theoretical Physics, ETH Zurich, 8093 Zurich, Switzerland}

\date{22.12.2026}

\theoremstyle{definition}
\newtheorem{definition}{Definition}
\theoremstyle{plain}
\newtheorem{proposition}{Proposition}

\theoremstyle{remark}
\newtheorem{remark}{Remark}

\newcommand{\Nnum}{N}
\newcommand{\Mprz}{M}
\newcommand{\Out}{\Omega}
\newcommand{\out}{\omega}
\newcommand{\Hash}{\mathsf{H}}
\newcommand{\XOF}{\mathsf{XOF}}
\newcommand{\ctx}{\mathsf{ctx}}
\newcommand{\cert}{\mathsf{cert}_c}
\newcommand{\hu}{h_U}
\newcommand{\com}{c}
\newcommand{\qr}{r}
\newcommand{\sig}{\sigma}
\newcommand{\seed}{s}
\newcommand{\negl}{\mathrm{negl}}
\newcommand{\View}{\mathsf{View}}
\newcommand{\Verify}{\mathsf{Verify}}
\newcommand{\Sample}{\mathsf{Sample}}
\newcommand{\enc}[1]{\langle #1 \rangle}
\newcommand{\concat}{\,\|\,}
\newcommand{\tR}{t_R}
\newcommand{\Deal}{\mathsf{Deal}}
\newcommand{\Com}{\mathsf{Com}}
\newcommand{\Resolve}{\mathsf{Resolve}}

\definecolor{brass}{RGB}{196,156,58}
\definecolor{brassdark}{RGB}{140,104,30}
\definecolor{wood}{RGB}{236,214,170}
\tikzset{
  pics/drum/.style args={#1/#2}{code={
    \def\R{#1}
    \fill[brassdark] (-1.42*\R,-2*\R) rectangle (1.42*\R,-1.9*\R);
    \foreach \xl in {-1.32,1.08}{
      \shade[left color=brassdark, right color=brass!70, middle color=brass!40]
        ({\xl*\R},-1.9*\R) -- ({\xl*\R},0.2*\R) arc (180:0:{0.12*\R}) -- ({(\xl+0.24)*\R},-1.9*\R) -- cycle;
      \draw[brassdark, line width=0.4pt]
        ({\xl*\R},-1.9*\R) -- ({\xl*\R},0.2*\R) arc (180:0:{0.12*\R}) -- ({(\xl+0.24)*\R},-1.9*\R);
    }
    \draw[brassdark, line width=1.2pt] (-1.08*\R,0) -- (1.08*\R,0);
    \draw[brassdark!80!black, line width=1pt] (0,-1.66*\R) -- (0,-1.98*\R);
    \draw[brassdark!80!black, line width=1pt] (-0.22*\R,-1.98*\R) -- (0.22*\R,-1.98*\R);
    \fill[brassdark!70!black] (-0.42*\R,-1.66*\R) rectangle (0.42*\R,-1.61*\R);
    \draw[gray!70, line width=0.5pt] (0,-1.61*\R) -- (0,-1.55*\R);
    \draw[gray!70, fill=cyan!8, line width=0.5pt]
      (-0.26*\R,-1.45*\R) arc (180:360:{0.26*\R} and {0.1*\R}) -- cycle;
    \draw[gray!70, line width=0.5pt] (0,-1.45*\R) ellipse ({0.26*\R} and {0.03*\R});
    \foreach \i in {0,...,7}{
      \pgfmathsetmacro{\fy}{-1.0*\R-0.055*\R*\i}
      \pgfmathsetmacro{\fx}{0.004*\R*\i*\i}
      \pgfmathsetmacro{\fr}{0.17*\R*(1-\i/9)}
      \draw[brass, line width=0.6pt] (\fx,\fy) ellipse ({\fr} and {0.03*\R});
    }
    \begin{scope}
      \clip (0,0) circle (\R);
      \fill[wood] (-\R,-\R) rectangle (\R,-0.25*\R);
      \pgfmathsetseed{7}
      \foreach \i in {1,...,110}{
        \pgfmathsetmacro{\px}{(rnd*2-1)*\R}
        \pgfmathsetmacro{\py}{-\R+rnd*0.8*\R}
        \fill[wood!80!brown] (\px,\py) circle (0.045*\R);
      }
    \end{scope}
    \shade[ball color=brass!30, opacity=0.25] (0,0) circle (\R);
    \draw[brass, line width=1.2pt] (0,0) circle (\R);
    \foreach \a in {20,40,...,160}{
      \draw[brass, line width=0.5pt] (0,0) ellipse ({\R*cos(\a)} and \R);
    }
    \foreach \b in {-60,-30,30,60}{
      \draw[brass, line width=0.5pt] (0,{\R*sin(\b)}) ellipse ({\R*cos(\b)} and {0.1*\R*cos(\b)});
    }
    \draw[brass, line width=0.8pt] (-\R,0) -- (\R,0);
    \fill[brassdark] (0,0) circle (0.06*\R);
    \draw[-{Stealth[length=2mm]}, gray, line width=0.8pt] (130:1.15*\R) arc (130:50:1.15*\R);
    \node[align=center, font=\footnotesize, anchor=south] at (0,{1.15*\R+0.15}) {#2};
  }}
}

\begin{document}

\maketitle

\begin{abstract}
Every year on the 22nd of December, the Spanish Christmas Lottery gives away thousands of million of euros in prizes among the holders of \num{1807} winning numbers.
Although the ceremony is public, broadcast live and supervised by officials, no one watching it can verify \emph{a posteriori} that the winning numbers were drawn uniformly at random. Worse still, no one can rule out that somebody knew some of them in advance.
We analyze the complete lists of winning numbers from 2011 to 2025 and find them compatible with an ideal uniform draw. However, we argue that statistical compatibility is not evidence of fairness. A perfectly predictable draw would pass the same statistical tests.
We then formalize what it means for a lottery draw to be uniform, unpredictable and publicly verifiable, and propose a protocol that meets these requirements by combining two independent sources of randomness: the public randomness beacon produced by the drand \emph{quicknet} network of the League of Entropy, and fresh randomness produced on site by a quantum random number generator, committed to before the beacon round is released.
Anyone who knows which commitment was shown during the live broadcast can verify the outcome of the draw from a short public transcript.
The draw remains uniform and unpredictable as long as \emph{at least one} of the two sources is honest, and more than two thirds of a small group of independent custodians, who prevent the operator from aborting the draw, are honest too. In particular, an adversary who fully compromises the drand network learns nothing about the winning numbers, which greatly reduces the incentive to attack, bribe or take down the randomness beacon.
We conclude with a discussion of the limitations of the protocol and open problems, most notably the migration to a post-quantum randomness beacon.
\end{abstract}

\section{Introduction}
\label{sec:introduction}

Every 22nd of December, millions of people follow the draw of the Spanish Christmas Lottery, a special draw of the weekly national lottery run by Spain's state-owned \emph{Loterías y Apuestas del Estado} (SELAE).
It is the biggest lottery draw worldwide as measured by the total prize payout: in 2026, tickets worth a total of EUR~\num{4100} million were issued, of which up to \SI{70}{\percent}, that is EUR~\num{2870} million, is returned in prizes~\citep{selae-dossier-2026}.
It is also the second longest continuously running lottery in the world~\citep{christmaslottery-wiki}. The first Christmas draw took place in Cádiz in 1812, and it has been held every year since\footnote{The first draw of the modern National Lottery was held in Cádiz on 4 March 1812, 15 days before Spain's first Constitution was adopted. The origin of the Christmas draw is the one held on 18 December of the same year, although the name ``Sorteo de Navidad'' (Christmas Lottery) was first used in 1892.}.
For most Spaniards, buying a \emph{décimo} (a tenth of a ticket) and sharing it with family, friends and colleagues is as much a part of Christmas as the draw itself. Children also play a role in this special lottery draw: children from the \emph{Residencia San Ildefonso} sing, one by one, the winning numbers and their prizes for several hours on live television.\footnote{The Residencia San Ildefonso is a children's residence run by the Madrid City Council. It should not be confused with the Colegio San Ildefonso, a public school. Both originated from the same centuries-old institution, but only selected children of the Residencia sing in the draws. After they leave the Residencia, SELAE continues to support their studies, up to the highest university degree they pursue~\citep[p.~57]{selae-dossier-2026}.}

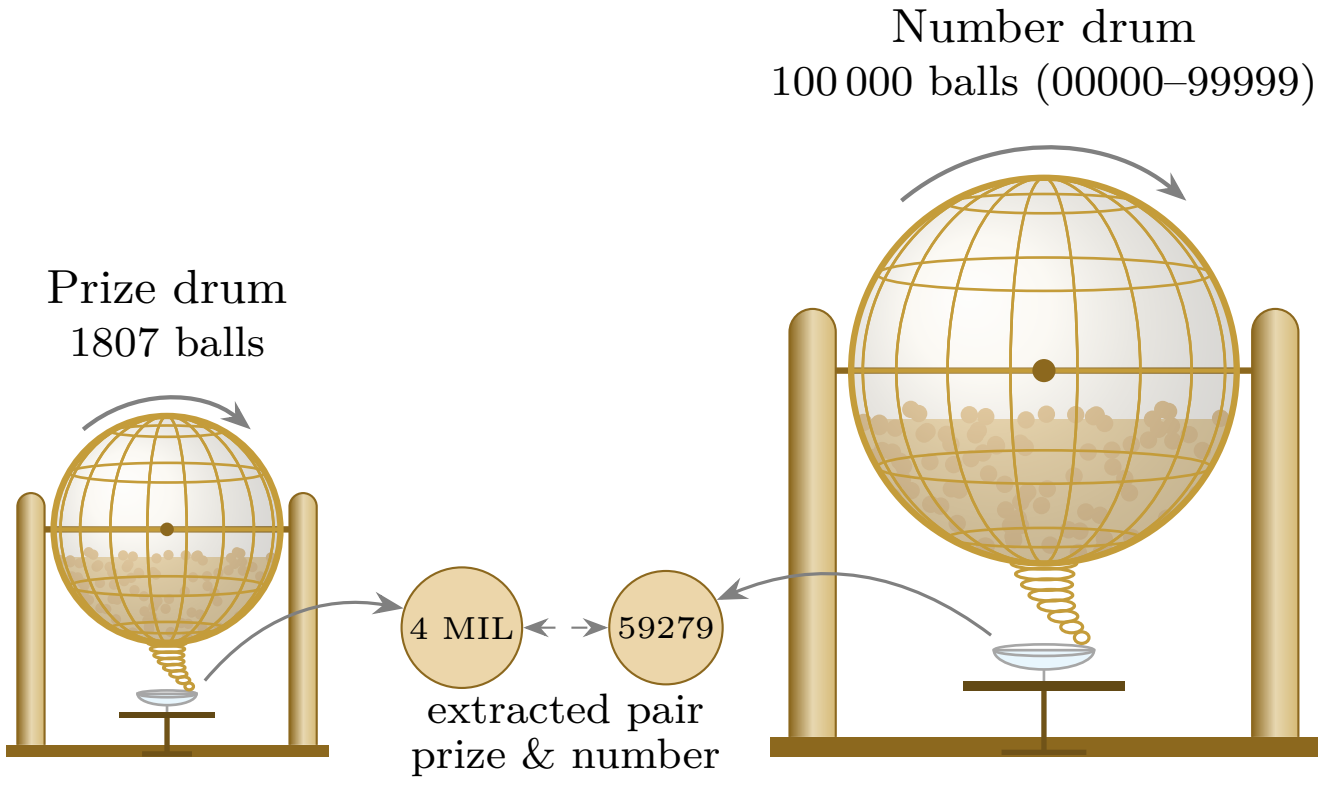
\begin{figure}[t]
    \centering
    \begin{tikzpicture}[>=Stealth]
      \pic at (0,-1.05) {drum={0.75/{Prize drum\\[-1pt]\scriptsize \num{1807} balls}}};
      \pic at (5.8,0) {drum={1.275/{Number drum\\[-1pt]\scriptsize \num{100000} balls ($00000$--$99999$)}}};
      \node[circle, draw=brassdark, fill=wood, inner sep=1pt, minimum size=7.5mm, font=\tiny] (prz) at (1.95,-1.7) {4~MIL};
      \node[circle, draw=brassdark, fill=wood, inner sep=1pt, minimum size=7.5mm, font=\tiny] (num) at (3.3,-1.7) {$59279$};
      \draw[->, gray, line width=0.6pt] (0.25,-2.05) to[bend left=30] (prz);
      \draw[->, gray, line width=0.6pt] (5.45,-1.75) to[bend right=30] (num);
      \draw[<->, gray, dashed] (prz) -- node[below=3mm, font=\scriptsize, text=black, align=center] {extracted pair\\[-1pt]prize \& number} (num);
    \end{tikzpicture}
    \caption{Schematic of the two drums used in the draw of the Spanish Christmas Lottery. The large drum contains one boxwood ball for each of the \num{100000} numbers, and the small drum one ball for each of the \num{1807} prizes. Both drums rotate during the draw and release one ball at a time. Each number ball is paired with the prize ball extracted at the same time, as described in \cref{subsec:draw}.}
    \label{fig:drums}
\end{figure}

Despite its scale, the integrity of the draw relies completely on trust.
The winning numbers are produced by a physical process (two rotating drums filled with wooden balls, see \cref{fig:drums}) that is carefully supervised, but whose fairness cannot be checked by anyone a posteriori.
A viewer watching the broadcast can see that balls come out of the drums, but cannot verify that the balls were all identical, that the drums mixed them well, that no ball was swapped, or that nobody knew in advance which numbers would come out.
This is not just a hypothetical concern. In the 1980 Pennsylvania Lottery, the so-called \emph{Triple Six Fix}, all but two of the balls of a televised draw were injected with paint to make them heavier, so that the winning combination was drawn from a small set of numbers known to the conspirators, which included the host of the show~\cite{pennsylvania1980-wiki}.
When lotteries moved to digital random number generators, the attack surface moved as well. Between 2005 and 2011, the security director of the US Multi-State Lottery Association installed code in the machines generating the winning numbers that allowed him and his partners in crime to predict them on certain days of the year~\cite{hotlotto-wiki}.
More recently, the Philippine Grand Lotto of October 2022, in which \num{433} tickets shared the jackpot with the combination $9$--$45$--$36$--$27$--$18$--$54$,\footnote{The combination consists of all multiples of $9$ between $1$ and $55$. The unusually high number of winners seems to be explained by the fact that many players like to bet on multiples of $9$, which, if anything, shows that we humans are terrible at sampling numbers uniformly at random.} showed that even an honest draw can trigger widespread suspicion if there is no way for the public to verify it~\cite{grandlotto2022-cna}.

In all these cases, the problem is the same: the public cannot verify a posteriori that the winning numbers were (i) drawn uniformly at random and (ii) unpredictable to everybody, including the organizers, until the moment of the draw.
Statistics alone also cannot help with this problem. As we show in \cref{sec:spanish-lottery}, the winning numbers of the Spanish Christmas Lottery since 2011 are compatible with a uniform draw, but this would remain true with the output of a pseudorandom generator whose seed is known to an insider.
Statistical tests can be useful to detect large biases, such as the one introduced by the weighted balls of the Triple Six Fix, but they can never detect all kinds of advantages, e.g., someone knowing a winning number before the draw.

Cryptography allows addressing this problem differently. Instead of verifying the \emph{output} of the draw, one can verify the \emph{process} that produced it. Since the seminal work of Rabin~\citep{rabin1983transaction}, \emph{randomness beacons}, i.e., services that periodically publish fresh random values, have been proposed to provide public, unpredictable randomness that anybody can later audit~\citep{kelsey2019nist,syta2017scalable,choi2023sok}.
Among them, the drand network operated by the \emph{League of Entropy}~\citep{drand-docs,league-of-entropy} is the most widely used. A group of independent organizations jointly produce, every three seconds, a threshold BLS signature on the current round number~\citep{boneh2004short,boldyreva2003threshold}. The hash of this signature is a random value that nobody can predict as long as the number of dishonest organizations stays below the threshold parameter of the network, and that nobody can bias, since there is only one valid signature for each round. Anybody can verify that the randomness came from this signature at a given time using the fixed public key from the drand network.
This means, for example, that one could announce, before the tickets go on sale, that the winners of the next Christmas Lottery will be derived deterministically from the drand round produced at 09:00 on the 22nd of December.

Such a simple solution, however, would introduce a new and dangerous incentive. With thousands of millions of euros at stake, an adversary who learns the drand value before the sale of tickets closes would be able to profit immensely. The lottery would turn a public good, which is used today by many other applications, into a very attractive target. It would create an incentive to compromise or corrupt enough members of the League of Entropy, to attack their infrastructure, or simply to take the network down with a denial-of-service attack to force the organizers into a fallback procedure that might be easier to manipulate.
Conversely, relying only on a local random number generator operated by SELAE, even a high-quality quantum random number generator (QRNG)~\citep{herrero2017quantum,acin2016certified}, would bring us back to the starting point: the public would have to trust the organizer, without any possibility of independent verification.

In this work we propose a protocol that combines both sources of randomness in such a way that the best properties of each are preserved. Shortly before the draw, SELAE generates fresh randomness with a local QRNG and publicly commits to it. Only afterwards is the drand beacon for a pre-announced round released, and the winning numbers are then derived deterministically from these two random values. Our main contributions are the following:
\begin{itemize}
    \item We describe how the Spanish Christmas Lottery works and analyze the winning numbers from 2011 to 2025. We show that these historical numbers are compatible with an ideal uniform draw and we discuss why this, at least on its own, says nothing about fairness (\cref{sec:spanish-lottery}).
    \item We give precise definitions of \emph{uniformity}, \emph{unpredictability}, \emph{public verifiability} and \emph{source independence} for lottery draws (\cref{sec:properties}).
    \item We propose a concrete protocol for the Spanish Christmas Lottery based on drand and its quicknet network, and a local QRNG. We argue that it is uniform and unpredictable as long as at least one of the two sources and more than two thirds of the custodians are honest, and that the draw can be verified by anyone from a short public transcript and the commitment shown during the live broadcast (\cref{sec:protocol}). In particular, fully compromising the drand network, and nothing else, gives an adversary no advantage in predicting the winning numbers, which greatly reduces the incentive to attack it.
    \item We discuss the limitations of our proposal and identify open problems, including the migration to a randomness beacon that is secure against quantum adversaries (\cref{sec:conclusions}).
\end{itemize}

\paragraph{Related work.}
Publicly verifiable lotteries were first studied by Goldschlag and Stubblebine~\citep{goldschlag1998publicly}, who proposed using delaying functions to prevent the organizer from computing the outcome before ticket sales close, an idea later formalized as verifiable delay functions~\citep{boneh2018verifiable}.
Lenstra and Wesolowski~\citep{lenstra2017trustworthy} proposed \emph{unicorn}, a protocol where the public contributes inputs that are combined through a slow function, so that every contributor can verify that their input was taken into account.
Public sources such as financial data~\citep{clark2010use} and Bitcoin block headers~\citep{bonneau2015bitcoin} have also been studied as randomness beacons, with the caveat that powerful participants can bias them.
We refer to Choi et al.~\citep{choi2023sok} and Raikwar and Gligoroski~\citep{raikwar2022sok} for recent surveys on distributed randomness beacons.
At its core, our protocol is a variant of Blum's coin flipping by telephone~\citep{blum1983coin} between two parties, the organizer and the beacon, where the beacon is a public, non-interactive party whose output is uniquely determined in advance and verifiable by anyone.

\section{The Spanish Christmas Lottery}
\label{sec:spanish-lottery}

In this section we describe the rules and the draw of the Spanish Christmas Lottery, officially the \emph{Sorteo Extraordinario de Navidad}, using the published rules of the 2026 edition as a reference~\citep{selae-dossier-2026}, and analyze the winning numbers from 2011 to 2025.

\subsection{Numbers, series and tickets}
\label{subsec:tickets}

\begin{figure}[t]
    \centering
    \includegraphics[width=0.7\linewidth]{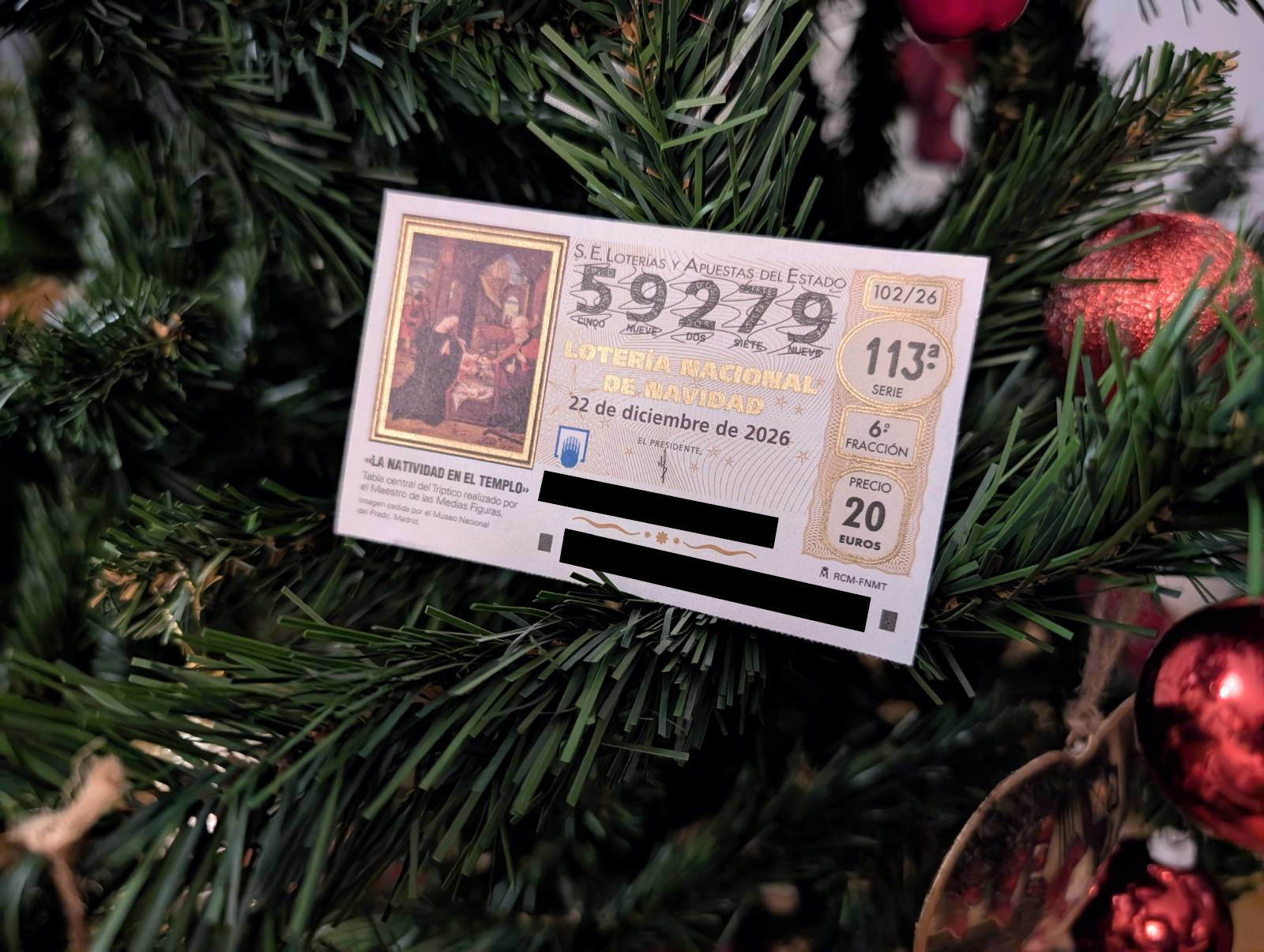}
    \caption{A décimo for the 2026 draw. The number, $59279$, is printed in large digits at the top, with each digit also spelled out in words underneath (\emph{cinco, nueve, dos, siete, nueve}). The column on the right shows: 1) the identifier of the draw, \emph{102/26} (draw no.~$102$ of 2026); 2) the series, \emph{113ª serie}, one of the \num{205} series of the number; 3) the fraction, \emph{6ª fracción}, which says that this is the sixth of the ten décimos of the billete; and 4) the price, \emph{20 euros}. The date of the draw, 22 December 2026, is printed below the name of the lottery, \emph{Lotería Nacional de Navidad}. Every year, SELAE collaborates with the Museo Nacional del Prado to include a painting from its collection on the décimos. In 2026 the choice is the central panel of the triptych \emph{The Annunciation, the Nativity and the Presentation in the Temple}~\citep[p.~8]{selae-dossier-2026}.}
    \label{fig:decimo}
\end{figure}

The lottery uses the $\Nnum = \num{100000}$ five-digit numbers from $00000$ to $99999$.
Unlike most lotteries, players do not pick their own numbers. Tickets are issued by SELAE with preprinted numbers and they are sold through a network of physical and online shops. Each number is printed in several \emph{series}. In 2026, there are \num{205} series, so that every number is printed on \num{205} tickets.
A full ticket (\emph{billete}) costs EUR~\num{200} and is divided into ten \emph{décimos} of EUR~\num{20} each (see \cref{fig:decimo}). In total, $\num{205} \times \num{100000} = \num{20.5}$ million tickets, or \num{205} million décimos, are issued, for a total emission of EUR~\num{4100} million.
Tickets are on sale for several months before the draw. Note that with this system it is not possible for players to buy arbitrary numbers, and they are limited to choose from the numbers available at a given shop. People in Spain even travel to different cities just to buy a décimo of a particular number since it is possible to search where each number is being sold.

\subsection{Prizes}
\label{subsec:prizes}

\begin{table}[t]
    \centering
    \begin{tabular}{@{}lrrr@{}}
        \toprule
        Prize & Numbers & \euro{} per ticket & \euro{} per décimo \\
        \midrule
        \multicolumn{4}{@{}l}{\emph{Drawn directly from the drums}} \\
        First prize (\emph{El Gordo}) & \num{1} & \num{4000000} & \num{400000} \\
        Second prize & \num{1} & \num{1250000} & \num{125000} \\
        Third prize & \num{1} & \num{500000} & \num{50000} \\
        Fourth prizes & \num{2} & \num{200000} & \num{20000} \\
        Fifth prizes & \num{8} & \num{60000} & \num{6000} \\
        \emph{Pedrea} & \num{1794} & \num{1000} & \num{100} \\
        \midrule
        \multicolumn{4}{@{}l}{\emph{Derived from the main prizes}} \\
        Neighbors of the first prize ($\pm 1$) & \num{2} & \num{20000} & \num{2000} \\
        Neighbors of the second prize ($\pm 1$) & \num{2} & \num{12500} & \num{1250} \\
        Neighbors of the third prize ($\pm 1$) & \num{2} & \num{9600} & \num{960} \\
        Same hundred as 1st, 2nd, 3rd and 4th prizes & $\num{5} \times \num{99}$ & \num{1000} & \num{100} \\
        Same last two digits as 1st, 2nd and 3rd prizes & $\num{3} \times \num{999}$ & \num{1000} & \num{100} \\
        Same last digit as 1st prize (\emph{reintegro}) & \num{9999} & \num{200} & \num{20} \\
        \bottomrule
    \end{tabular}
    \caption{Prizes of the Spanish Christmas Lottery per series. The \num{1807} prizes in the upper part correspond to the balls in the prize drum. The prizes in the lower part follow deterministically from the main winning numbers. A number can accumulate several of them. Note that the first and the last number, $00000$ and $99999$, are neighbors of each other, as stated in the rules of earlier draws~\citep{boe-navidad-2010}. Amounts are gross before taxes as in the official prize lists of 2013--2025~\citep{selae-lists}.}
    \label{tab:prizes}
\end{table}

Every year, exactly $\Mprz = \num{1807}$ numbers are drawn and receive a prize directly.
In addition, several smaller prizes are awarded to numbers that are \emph{close} to the main winning numbers.
\Cref{tab:prizes} lists all prizes, per ticket and per décimo.
Altogether, the prizes amount to EUR~\num{14} million per series, that is exactly \SI{70}{\percent} of the EUR~\num{20} million collected per series (before taxes). In total, there are \num{15304} prizes, with the big majority just receiving the price of the ticket (\emph{reintegro}). Note that prizes that correspond to unsold tickets are not paid out. This gives the operator a direct financial interest in which tickets count as unsold, which a verifiable draw must also take into account.

The probability that a given décimo wins the first prize, popularly known as \emph{El Gordo} (``the fat one''), is $1/\Nnum = \num{e-5}$. To put this probability in perspective, consider a player who buys \num{10} décimos with different numbers every year, starting at the age of \num{18}, and who lives as long as the current life expectancy at birth in Spain, \num{84.05} years~\citep{ine-mnp-2025}.
Such a player takes part in \num{66} draws, and in each of them wins the first prize with probability $10/\Nnum = \num{e-4}$.
The probability of winning \emph{El Gordo} at least once in a lifetime is therefore
\begin{equation*}
    1 - \left(1 - \num{e-4}\right)^{66} \approx \num{6.6e-3},
\end{equation*}
that is, about one in \num{150}, after spending a total of EUR~\num{13200} on décimos.\footnote{If the same EUR~\num{200} were instead invested every year, assuming a very conservative real return of \SI{3}{\percent} per year after fees, the player would end up with about EUR~\num{41000} in today's euros, roughly three times the amount invested.}

\subsection{The draw}
\label{subsec:draw}

The draw is held in the morning of the 22nd of December at the Teatro Real in Madrid, in front of an audience~\citep{infobae2026teatroreal}, and is broadcast live on national television and radio.
It uses two drums made of an alloy of brass and bronze~\citep[p.~48]{selae-dossier-2026}.
The large drum contains \num{100000} balls engraved with the numbers $00000$ to $99999$.
The small drum contains $\Mprz = \num{1807}$ balls engraved with the prizes listed in the upper part of \cref{tab:prizes}.
All balls are made of boxwood, are engraved by laser, and have the same weight and size: \SI{3}{\gram} and \SI{18}{\milli\metre} in diameter~\citep[pp.~23 and~49]{selae-dossier-2026}.
The balls are examined and counted on the 21st of December~\citep[p.~17]{selae-dossier-2026}.
The number balls are stored in \num{200} racks (\emph{liras}) of \num{500} balls each, which are emptied into a hopper (\emph{tolva}) that feeds the number drum~\citep[pp.~48--49]{selae-dossier-2026}.
At 8:30 on the day of the draw, the presiding board is constituted and authorizes the start of the draw.
In addition to its president, the board includes an \emph{interventor}, who acts as financial controller, and a \emph{fedatario público}, an official empowered to certify the proceedings.
The balls are then carried mechanically from the hopper into the drums, the drums are closed and, at a signal from the president, both start rotating at the same time~\citep[pp.~17--18]{selae-dossier-2026}.

\begin{figure}[t]
    \centering
    \begin{subfigure}[b]{0.325\linewidth}
        \centering
        \includegraphics[width=\linewidth]{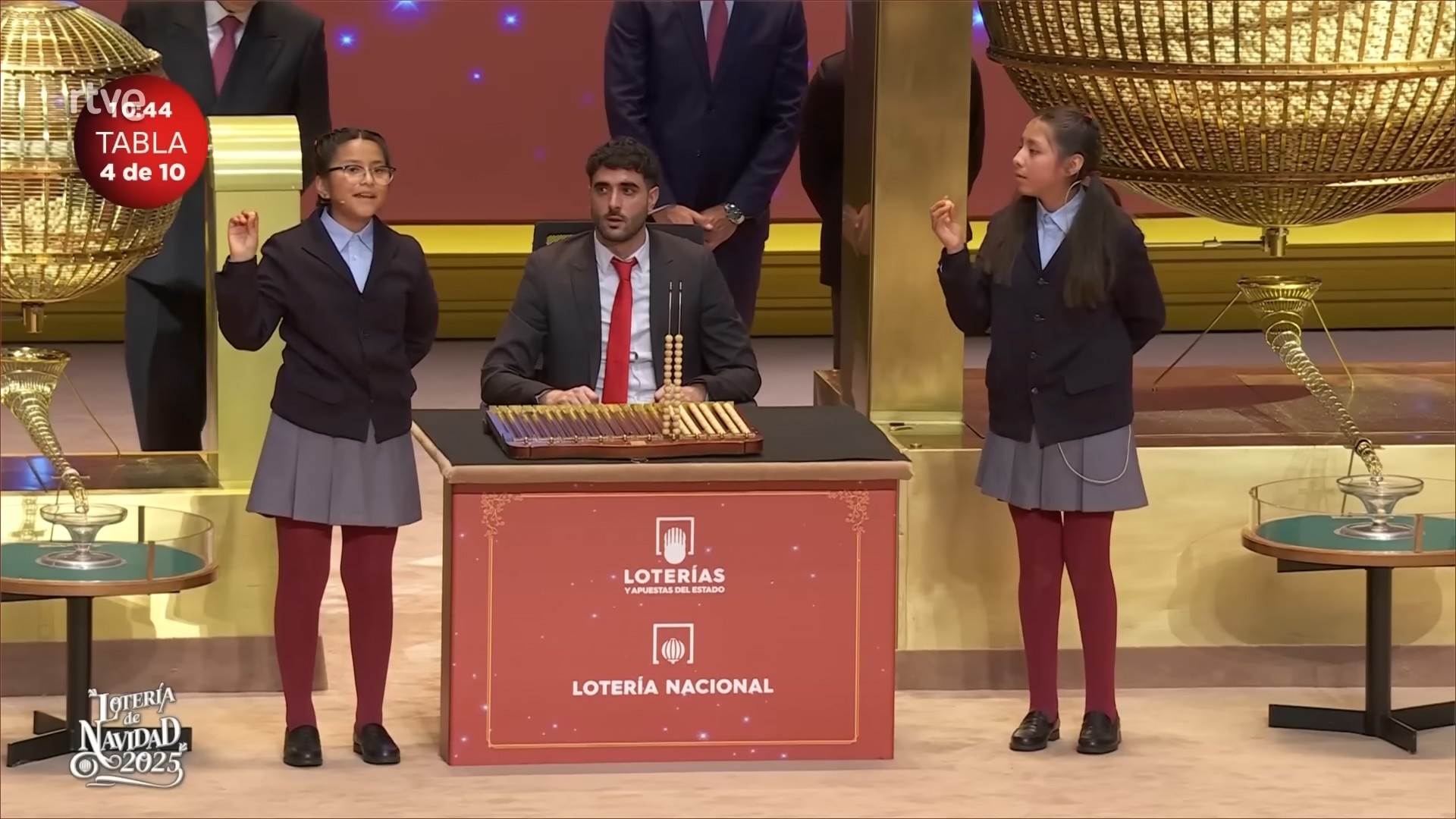}
        \caption{}
        \label{fig:draw-children}
    \end{subfigure}
    \hfill
    \begin{subfigure}[b]{0.325\linewidth}
        \centering
        \includegraphics[width=\linewidth]{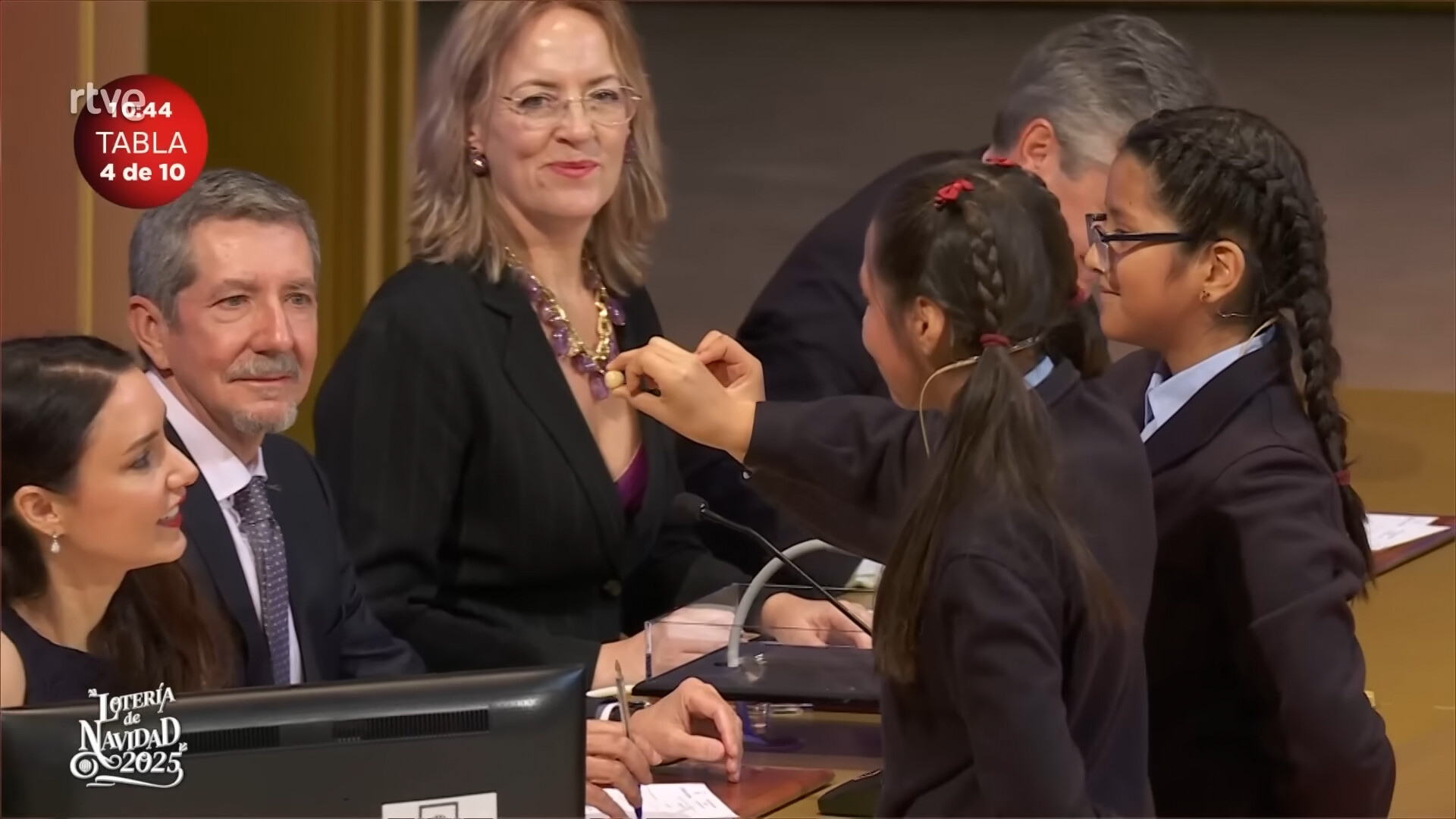}
        \caption{}
        \label{fig:draw-board}
    \end{subfigure}
    \hfill
    \begin{subfigure}[b]{0.325\linewidth}
        \centering
        \includegraphics[width=\linewidth]{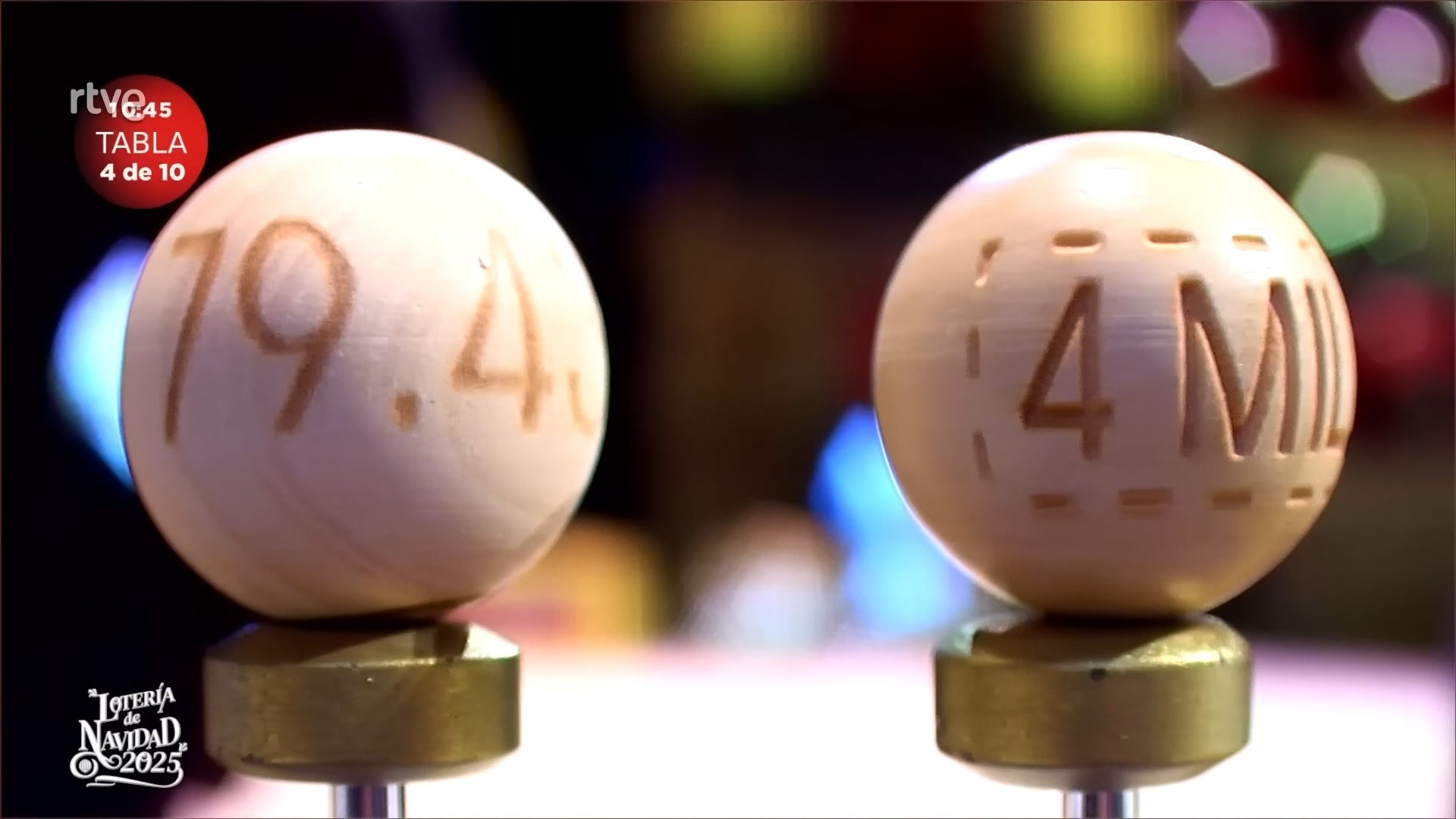}
        \caption{}
        \label{fig:draw-balls}
    \end{subfigure}
    \caption{Extraction of the first prize in the 2025 draw. (a)~Two girls pick the balls as they come out of the drums. The girl on the right sings the winning number, taken from the large drum, and the girl on the left sings the prize, taken from the small drum, in this case \emph{El Gordo}. (b)~The girls then show both balls to the presiding board. (c)~The balls are placed on a rotating platform so that they are shown live on television. Frames from the live broadcast of RTVE.}
    \label{fig:draw}
\end{figure}

During the draw, the drums release balls one at a time. For every extraction, a child from the Residencia San Ildefonso triggers the release mechanism to obtain a ball from the number drum while a second child does the same to obtain a ball from the prize drum. Two other children sing the number and the prize, and thread both balls on the wires of a \emph{tabla}, a display board with \num{10} wires that holds \num{200} balls of each kind (see \cref{fig:draw}). Throughout the draw, a team of about \num{50} people works on compiling the official list of prizes~\citep[p.~17]{selae-dossier-2026}. As each tabla is completed, an auxiliary board of SELAE staff checks it against provisional prize lists that are compiled in parallel in computer rooms at the Teatro Real and at SELAE, and corrects the lists if they differ. The presiding board checks the main prizes in the tabla, which is then locked with a padlock in front of all its members, with the agreement of the president and the interventor, and stays on stage in view of the audience.
The draw finishes when the prize drum is empty, after \num{1807} extractions and about four hours~\citep[pp.~7 and~17--18]{selae-dossier-2026}.
Afterwards, all tablas are checked again against the computer lists, and a final review is carried out at the Fábrica Nacional de Moneda y Timbre\footnote{Despite its old-fashioned name (literally, ``National Factory of Coin and Stamp''), this is the same institution that issues the digital certificates that Spanish citizens can request to deal with the public administration online or to sign documents electronically.}, the Spanish state mint and printing works, which produces the official list of prizes.
The list is distributed on the afternoon of the draw~\citep{selae-lists}, and it is the only valid record for paying prizes. It is possible, and it has happened in the past, that a number is sung incorrectly. Ticket owners cannot claim a prize with a number that is not included in this final list, even if that number was sung during the draw ceremony.
The tablas are displayed at SELAE's headquarters for up to seven days for anyone to see~\citep[pp.~18--19]{selae-dossier-2026}.

Mathematically, if the drums are perfect, the procedure selects an ordered sequence of $\Mprz$ distinct numbers uniformly at random among all $\Nnum!/(\Nnum-\Mprz)!$ possibilities, and pairs it with a uniformly random permutation of the prize balls.
The result is therefore a uniformly random injective assignment of the \num{1807} prize balls to numbers, together with the order in which they are revealed.

\subsection{What can be verified today}
\label{subsec:what-can-be-verified}

The draw incorporates several measures that make cheating difficult. The balls are identical in weight and size and are examined and counted the day before, the draw is held in public, the tablas are locked and kept in view of the audience, the list of prizes is checked several times, and the whole procedure is supervised by a presiding board that includes a fedatario público~\citep[pp.~17--19 and~23]{selae-dossier-2026}.
However, all of them are \emph{procedural} and depend fully on trust.
The up to \num{600} members of the public in the Teatro Real~\citep{infobae2026teatroreal} and the millions of people following the draw on television see the balls come out of the drums, but none of them can examine the balls or the drums.
Nobody can check after the draw that the drums were mixed well enough, that the balls had no hidden defects, or that a skilled hand did not swap a ball.
Most importantly, nobody can check that the winning numbers were not known to someone before the draw.
The only tool left to an external observer is statistics.

\subsection{Analysis of past winning numbers}
\label{subsec:analysis}

SELAE publishes the official lists of prizes as PDF documents~\citep{selae-lists}, but only from 2013 onwards.
The lists from 2007 to 2012 are not available on its website. We obtained them from SELAE through a public information request under the Spanish transparency law, and we have made all the lists from 2007 to 2025, together with the numbers extracted from the PDFs, publicly available~\citep{mendezveiga2026dataset}. From each list we discarded the numbers that only received a derived prize (lower part of \cref{tab:prizes}), keeping only the numbers drawn from the drums.
Until 2010, the lottery used only the \num{85000} numbers from $00000$ to $84999$, and \num{1787} numbers were drawn every year. Since 2011, it uses all \num{100000} numbers and draws \num{1807} of them.
For this reason we restrict our analysis to the \num{15} draws from 2011 to 2025, which follow the current rules.
This yields $\num{15} \times \num{1807} = \num{27105}$ winning numbers.

\begin{figure}[t]
    \centering
    \includegraphics[width=\linewidth]{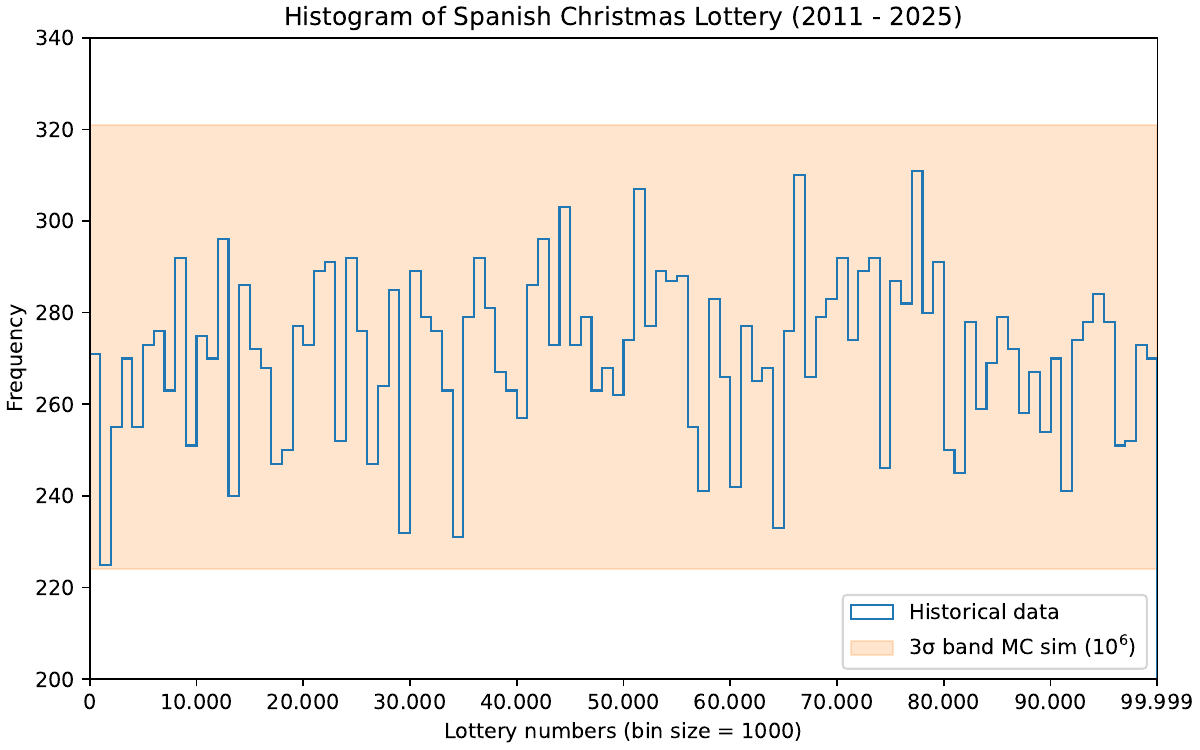}
    \caption{Histogram of the \num{27105} numbers drawn in the Spanish Christmas Lottery from 2011 to 2025, with bins of \num{1000} consecutive numbers. The shaded area is the $3\sigma$ band (percentiles \SI{0.135}{\percent} and \SI{99.865}{\percent}) obtained from a Monte Carlo simulation of \num{e6} histories of \num{15} ideal draws. The official prize lists and the extracted winning numbers are available in~\citep{mendezveiga2026dataset}.}
    \label{fig:histogram}
\end{figure}

\Cref{fig:histogram} shows the histogram of these numbers with bins of \num{1000} numbers.
For an ideal draw, each bin should contain on average $\num{27105}/\num{100} \approx \num{271.1}$ numbers.
To quantify the expected fluctuations, we simulated \num{e6} independent histories of \num{15} draws, each consisting of \num{1807} numbers sampled uniformly at random without replacement from $\{0,\dots,\num{99999}\}$, and computed the $3\sigma$ band for a Gaussian distribution, which corresponds to the \SI{0.135}{\percent} and \SI{99.865}{\percent} percentiles of the simulated counts. Since all bins have the same distribution, we combined the counts of all bins.
The resulting band, between \num{224} and \num{321} counts per bin, is also shown in \cref{fig:histogram}.
All \num{100} bins of the historical data lie within the band, with a minimum of \num{225} and a maximum of \num{311}. This is the typical behavior, since all bins lie within the band in \SI{78}{\percent} of the simulated histories.

Standard goodness-of-fit tests~\citep{knuth1997art} lead to the same conclusion. A $\chi^2$ test with \num{100} bins gives $\chi^2 = \num{115.0}$ with \num{99} degrees of freedom ($p = \num{0.13}$, or $p = \num{0.10}$ when the null distribution is estimated with the Monte Carlo simulation, which accounts for sampling without replacement). The largest deviation of a bin from its expected value, \num{46.1}, is equalled or exceeded in \SI{37}{\percent} of the simulated histories. A Kolmogorov--Smirnov test against the uniform distribution gives $p = \num{0.40}$.
The first and last digits of the winning numbers are also consistent with a uniform distribution ($\chi^2$ tests with $p = \num{0.11}$ and $p = \num{0.51}$, respectively). These last three $p$-values are asymptotic. They do not account for sampling without replacement and are therefore slightly too large. For example, the test of the first digit is the same as the $\chi^2$ test with bins of \num{10000} numbers, for which the simulation gives $p = \num{0.10}$ (see \cref{tab:widths}).

The choice of bins of \num{1000} numbers is arbitrary, and the result of the $\chi^2$ test depends on it. \Cref{tab:widths} shows the $p$-values for ten different widths, estimated with \num{e5} simulated histories. The smallest one, $p = \num{0.006}$, is obtained with bins of \num{500} numbers. This width is interesting because it matches the size of the racks where the balls are stored (see \cref{subsec:draw}). However, we do not know whether each rack holds consecutive numbers. It might be convenient for the inspection the day before the draw, but this is not specified in the published rules~\citep{selae-dossier-2026}. Note that when the same data is tested in ten different ways, a small $p$-value is more likely to appear by chance. In \SI{4}{\percent} of the simulated histories, at least one of the ten widths gives a $p$-value as small as this one. We do not consider this result evidence of bias, especially in combination with the other tests described in this section. Future draws will provide independent data to test this particular width again.

\begin{table}[t]
    \centering\small
    \begin{tabular}{@{}lrrrrrrrrrr@{}}
        \toprule
        Bin width & \num{100} & \num{200} & \num{250} & \num{500} & \num{1000} & \num{2000} & \num{2500} & \num{5000} & \num{10000} & \num{20000} \\
        \midrule
        $p$-value & \num{0.29} & \num{0.058} & \num{0.045} & \num{0.006} & \num{0.10} & \num{0.15} & \num{0.15} & \num{0.011} & \num{0.10} & \num{0.044} \\
        \bottomrule
    \end{tabular}
    \caption{Dependence of the $\chi^2$ test on the bin width. The $p$-values are not corrected for multiple tests, and they are not independent, since all of them are computed from the same \num{27105} winning numbers.}
    \label{tab:widths}
\end{table}

The test can also miss a real bias. We simulated draws with biased drums and counted how often the $\chi^2$ test with bins of \num{1000} numbers rejects uniformity at the \SI{5}{\percent} level. If the balls of the lower half of the numbers are \SI{5}{\percent} more likely to be drawn, and those of the upper half \SI{5}{\percent} less likely, the bias is detected in \SI{98.5}{\percent} of the simulated histories, but only in \SI{18}{\percent} if the difference is \SI{2}{\percent}. Similarly, if the balls of ten racks (\num{5000} consecutive numbers) are \SI{20}{\percent} more likely to be drawn, the bias is detected in \SI{90}{\percent} of the histories, but only in \SI{23}{\percent} if they are \SI{10}{\percent} more likely. Fifteen draws are therefore enough to detect large manipulations, but not small ones. Including the older draws from 2007 to 2010 in the analysis would be challenging since those draws used different rules (i.e., less balls in both drums as mentioned before), and in any case it would not help much for the statistical conclusions. Nineteen draws would still not be enough to detect small biases.

Finally, we looked at how often the same number is drawn in different years. If the draws are ideal and independent, the number of years in which a fixed number wins a prize follows a binomial distribution with \num{15} trials and success probability $\num{1807}/\num{100000}$.
\Cref{tab:repetitions} shows that the observed frequencies match the expected ones remarkably well. The most extreme case is the number $00219$, which was drawn in five of the fifteen years (2013, 2020, 2022, 2024 and 2025). Although this may seem suspicious at first, the probability that at least one of the \num{100000} numbers is drawn five or more times in fifteen years is about \SI{39}{\percent}.

\begin{table}[t]
    \centering
    \begin{tabular}{@{}lrrrrrrr@{}}
        \toprule
        Years drawn, $y$ & \num{0} & \num{1} & \num{2} & \num{3} & \num{4} & \num{5} & $\geq \num{6}$ \\
        \midrule
        Observed & \num{76047} & \num{21044} & \num{2682} & \num{212} & \num{14} & \num{1} & \num{0} \\
        Expected & \num{76069.0} & \num{20998.0} & \num{2704.9} & \num{215.7} & \num{11.9} & \num{0.5} & \num{0.02} \\
        \bottomrule
    \end{tabular}
    \caption{Number of lottery numbers that were drawn in exactly $y$ of the \num{15} draws between 2011 and 2025, compared to the expected values for ideal, independent draws.}
    \label{tab:repetitions}
\end{table}

In summary, the past winning numbers are compatible with an ideal draw, and we find no evidence of bias\footnote{This is assuming that the same bias existed in the 15 draws. A very clever and malicious operator could have also change the bias every year so that they cancel out in statistical tests like the ones we did here, while retaining some small advantage in each individual draw.} in the physical process after taking into account the number of tests performed. However, we stress that this is all statistics can tell us. We would have reached the same conclusion if all the numbers were produced by a pseudorandom generator whose seed is known to an insider, or by an ideal draw in which an insider learned a single winning number before the sale closes.
Unpredictability, which is the most important property in a lottery, is a property of the \emph{process}, not of its output, and cannot be proved with statistical tests.
This motivates the approach taken in the rest of this paper.

\section{Unpredictable and verifiable winners}
\label{sec:properties}

In this section we define the properties that we expect from a lottery draw.
These definitions are informal in some technical details, but precise enough to state clearly what our protocol achieves and under which assumptions.

\subsection{Setting}
\label{subsec:setting}

Let $\Nnum = \num{100000}$ and $\Mprz = \num{1807}$, let $[n] = \{0, 1, \dots, n-1\}$, and let $P = (P_0, \dots, P_{\Mprz-1})$ be the list of prizes of the upper part of \cref{tab:prizes} in a fixed canonical order (first prize, second prize, third prize, the two fourth prizes, the eight fifth prizes and the \num{1794} prizes of the pedrea).
The \emph{outcome} of a draw is a pair $\out = (w, \rho)$, where $w = (w_0, \dots, w_{\Mprz-1})$ is a sequence of $\Mprz$ distinct numbers in $[\Nnum]$, and $\rho$ is a permutation of $[\Mprz]$.
Number $w_i$ receives prize $P_i$, and $\rho$ determines the order in which the pairs $(w_i, P_i)$ are revealed during the ceremony.
The derived prizes of \cref{tab:prizes} follow deterministically from $w$.
We denote by $\Out$ the set of all outcomes, so that
\begin{equation}
    \abs{\Out} = \frac{\Nnum!}{(\Nnum-\Mprz)!} \cdot \Mprz! .
\end{equation}
An ideal draw outputs $\out$ uniformly at random from $\Out$.

The draw is run by an \emph{operator} (SELAE) at a pre-announced time $t^\ast$.
Tickets are sold until some time $t_{\mathrm{close}} < t^\ast$.
The operator is assisted by $m = 3f+1$ \emph{custodians}, independent parties who can complete the draw if the operator does not. At most $f$ of them are assumed to be corrupted. Their role is described in \cref{subsec:building-blocks}.
After the draw, the operator publishes the outcome together with a \emph{transcript} $T$, which contains all the information needed to check it.
A \emph{verifier} is anybody, at any point in time after the draw, who wants to check the outcome.
Verifiers have no secret information and do not trust the operator.

\subsection{Adversaries}
\label{subsec:adversaries}

We consider computationally bounded adversaries that can take any of the following roles, or combinations of them:
\begin{itemize}
    \item $\mathcal{A}_{\mathrm{op}}$, a \emph{malicious operator}: it controls the operator and all its equipment, including the local QRNG, and it may deviate arbitrarily from the protocol. This includes insiders and external attackers who compromise the operator's systems.
    \item $\mathcal{A}_{\mathrm{rb}}$, a \emph{compromised randomness beacon}: it controls enough nodes of the beacon network, or enough of their key shares, to learn its outputs at any time in advance, and possibly to prevent their publication. Note that the two capabilities have different thresholds (see \cref{subsec:building-blocks}). Preventing publication may require fewer nodes than learning the outputs, and an adversary that can only do the former is, as far as the draw is concerned, no stronger than $\mathcal{A}_{\mathrm{net}}$.
    \item $\mathcal{A}_{\mathrm{net}}$, a \emph{network adversary}: it can delay, drop or inject messages on public networks and launch denial-of-service attacks, but it controls neither the operator nor the beacon.
    \item $\mathcal{A}_{\mathrm{\$}}$, a \emph{wealthy adversary}: it has an unlimited amount of money, but controls neither the operator nor the beacon. It can buy as many tickets as it wants before $t_{\mathrm{close}}$, and after the draw it can offer honest winners more than their prize in exchange for their winning tickets.
\end{itemize}
Each of these adversaries may also corrupt custodians, at most $f$ unless stated otherwise.
An adversary may also hold tickets, and its goal is typically to predict the winning numbers before $t_{\mathrm{close}}$ (to buy the right tickets) or before $t^\ast$ (to buy them from other players), or to bias the outcome in favor of the numbers it holds.
The goal of $\mathcal{A}_{\mathrm{\$}}$ is different: it does not try to learn or influence the outcome, but to \emph{own} winning tickets, typically to launder money (see \cref{rem:wealthy}).

\subsection{Definitions}
\label{subsec:definitions}

For an adversary $\mathcal{A}$ and a time $t$, let $\View_{\mathcal{A}}(t)$ denote all the information available to $\mathcal{A}$ at time $t$, including its internal state and all public information.

\begin{definition}[Determined outcome]
    \label{def:determined}
    A draw protocol has a \emph{determined outcome} against a class of adversaries if, in every execution in which a commitment is certified by time $t_c$, there is a value $\out^\ast$, fixed by the certified commitment and the beacon value $\sig_R$ alone, such that, except with negligible probability:
    \begin{enumerate}
        \item no adversary in the class can make the verifiers accept an outcome $\out \neq \out^\ast$, and
        \item once $\sig_R$ is public, unless the draw has been cancelled before (see \cref{rem:liveness}), $\out^\ast$ can be computed and proven to the verifiers without the cooperation of the operator.
    \end{enumerate}
\end{definition}

\begin{definition}[Uniformity]
    \label{def:uniformity}
    A draw protocol with a determined outcome is \emph{uniform} against a class of adversaries if, for every adversary $\mathcal{A}$ in the class, the distribution of $\out^\ast$ is computationally indistinguishable from the uniform distribution over $\Out$.
\end{definition}

Note that $\out^\ast$ is defined whether or not the operator completes the protocol. If we only required uniformity of the \emph{accepted} outcomes, an operator that stops whenever it dislikes the result would bias them. Uniformity alone does not exclude that someone knows the outcome in advance. As mentioned before, a pseudorandom generator with a seed known to an insider is uniform. Unpredictability captures this. 

\begin{definition}[Unpredictability]
    \label{def:unpredictability}
    A draw protocol is \emph{unpredictable until time $t$} against a class of adversaries if, for every adversary $\mathcal{A}$ in the class,
    \begin{equation}
        \big( \View_{\mathcal{A}}(t), \out^\ast \big) \approx_c \big( \View_{\mathcal{A}}(t), \tilde{\out} \big),
    \end{equation}
    where $\out^\ast$ is the determined outcome of the protocol, $\tilde{\out}$ is sampled uniformly at random from $\Out$ independently of everything else, and $\approx_c$ denotes computational indistinguishability.
\end{definition}

In words, before time $t$ the adversary has no information about the outcome, beyond a negligible advantage. In particular, for every number $n$ that the adversary may choose to bet on based on its view, the probability that $n$ wins the first prize is at most $1/\Nnum + \negl$.
A draw that is unpredictable until some time $t$ against an adversary is also uniform against it, as can be seen by dropping the view from both sides. The converse is false, as the example of the pseudorandom generator shows. What happens after time $t$ does not matter for uniformity, because $\out^\ast$ is already fixed by \cref{def:determined}.

\begin{definition}[Public verifiability]
    \label{def:verifiability}
    A draw protocol is \emph{publicly verifiable} if there is an efficient, deterministic algorithm $\Verify$ that, given the public parameters of the draw, a transcript $T$ and an outcome $\out$, outputs \emph{accept} or \emph{reject}, such that:
    \begin{enumerate}
        \item \emph{Correctness:} if the operator follows the protocol, $\Verify$ accepts its transcript and outcome.
        \item \emph{Uniqueness:} no efficient adversary, even controlling the operator, can produce two transcripts $T, T'$ and outcomes $\out \neq \out'$ that are both accepted for the same draw.
        \item \emph{Soundness:} if $\Verify$ accepts $(T, \out)$, then $\out$ is the result of applying the public sampling procedure to inputs that were fixed, and publicly committed to, before the time until which unpredictability is claimed.
    \end{enumerate}
\end{definition}

Note that public verifiability does not mean that the verifier can test whether a single outcome ``looks random''. As discussed in \cref{subsec:analysis}, this is not possible. Instead, the verifier checks that the outcome was produced by a process that is guaranteed to be uniform and unpredictable under clearly stated assumptions, and that the operator had no freedom to choose a different outcome.
Crucially, verification can happen \emph{a posteriori}, and be done by anyone, without the need to attend the draw or to trust the people who did.

Finally, a protocol that combines several sources of randomness should not be weaker than any of them.

\begin{definition}[Source independence]
    \label{def:independence}
    A draw protocol that combines a randomness beacon and local randomness generated by the operator is \emph{source independent} if, as long as at most $f$ of its $m = 3f+1$ custodians are corrupted, it is uniform and unpredictable until $t^\ast$ both against $\mathcal{A}_{\mathrm{op}}$ (when the beacon is honest) and against $\mathcal{A}_{\mathrm{rb}}$ (when the operator is honest), and in both cases also against $\mathcal{A}_{\mathrm{net}}$, provided that $\mathcal{A}_{\mathrm{net}}$ cannot keep the value of an honest beacon from the public until the draw is cancelled (see \cref{rem:liveness}). The corrupted custodians may collude with the adversary.
\end{definition}

Source independence is important to decrease the incentive to attack the randomness beacon. An adversary who compromises the beacon, but neither the operator nor more than $f$ custodians, learns nothing about the outcome. Even an adversary who \emph{learns} both random values gains little, since the local randomness is generated after sales close, when tickets can no longer be bought through normal sales. No protocol with only two sources can protect against an adversary who \emph{controls} both. A malicious operator who knows the beacon value in advance can try different values of the local randomness until a number of its choice wins the first prize. This takes about $\Nnum = \num{e5}$ attempts on average, a matter of seconds on a single computer, and can be done before sales close, whatever the protocol prescribes. Compromising the beacon therefore keeps some value, but only for someone who also corrupts the operator. This reduces the incentive, but does not remove it. In \cref{sec:conclusions} we discuss how to add more independent sources.

\begin{remark}[Wealthy adversaries and money laundering]
    \label{rem:wealthy}
    None of the properties above protects against $\mathcal{A}_{\mathrm{\$}}$ and, in general, no draw protocol can. Buying tickets does not change the outcome. If the draw is unpredictable, an adversary holding décimos of $\ell$ distinct numbers wins the first prize with probability $\ell/\Nnum$, and its expected return is \SI{70}{\percent} of what it spends (before taxes), exactly the same as for any other player. It can still guarantee itself winning tickets, by buying every number, or by approaching the holders of winning tickets during or after the draw, when the outcome is public, and paying them more than the prize they would receive. In both cases it gives up some money, either the \SI{30}{\percent} that is not returned as prizes or the premium paid to the winners, and in exchange it obtains a prize paid by the State, which looks like a legitimate source of income. This makes lottery tickets an attractive tool for laundering money. Spanish courts have convicted several people of laundering drug money by repeatedly buying winning tickets and cashing them as if they had won the prizes themselves~\citep{sts202-2007,sts928-2016}, and the problem persists today~\citep{elespanol2024blanqueo}. The countermeasures are legal and administrative, e.g., identifying the people who collect large prizes, and reporting suspicious patterns. These measures are outside the scope of this paper. Our protocol does not prevent this attack. The outcome becomes known to everybody at the same time, so the adversaries have no more information than anybody else. They do have a few more hours to act on it, since all the winning numbers are known at the beginning of the ceremony, and not one by one as in the current draw (see \cref{subsec:practical}).
\end{remark}

\begin{remark}[Liveness]
\label{rem:liveness}
    The properties above concern the correctness of the outcome when the draw completes, not whether it completes.
    A network adversary can delay a draw, for example by taking down the beacon, and a malicious operator can refuse to start it.
    It is well known that a two-party coin flip cannot be both fair and guaranteed to terminate if one party may abort~\citep{cleve1986limits}.
    This is the reason our protocol relies on additional parties, the custodians of \cref{subsec:building-blocks}, who can complete the draw without the operator. We also require that, once a commitment is certified, the protocol never offers a fallback mechanism that changes the outcome when one of the parties stalls. Delays must only postpone the draw, never change its result. If the beacon value never appears, the only way out is to cancel the draw and refund all tickets. This is acceptable only if it is decided while nobody can know the outcome, so that it cannot be used to discard an unwanted result. Note that this issue is not an artifact of our protocol and it can happen with the current protocol, too. For example, the 2020 draw started late because one of the balls got stuck and did not fall into the drum~\citep{vertele2020retraso}.
\end{remark}

The current physical draw cannot be publicly verifiable in the sense of \cref{def:verifiability} since there is no transcript, and uniformity and unpredictability rest on the trust in the operator and in a physical process. A draw derived only from a public randomness beacon is publicly verifiable, and it is uniform and unpredictable if the beacon is honest, but it offers no protection against $\mathcal{A}_{\mathrm{rb}}$, and makes the beacon an extremely valuable target.
A draw derived only from local randomness, even if generated by a high-quality QRNG, is uniform and unpredictable against external adversaries, but offers no protection against $\mathcal{A}_{\mathrm{op}}$ and cannot be verified.
The protocol proposed in the next section combines the last two approaches to achieve public verifiability and source independence.

\section{Protocol}
\label{sec:protocol}

\subsection{Building blocks}
\label{subsec:building-blocks}

\paragraph{Hash functions.}
We use SHA3-256 as hash function $\Hash$ and SHAKE256 as extendable-output function $\XOF$~\citep{fips202}, and we model both as random oracles~\citep{bellare1993random} in the security analysis.
All inputs to $\Hash$ are prefixed by a domain-separation tag and encoded unambiguously. We write $\enc{a, b, \dots}$ for the concatenation of the length-prefixed encodings of $a, b, \dots$.

\paragraph{Commitment with verifiable recovery.}
To prevent a malicious operator from aborting the draw after learning the outcome (see \cref{subsec:practical}), the operator commits to $\qr$ and, at the same time, shares it among the $m = 3f+1$ custodians of \cref{subsec:setting}, of which at most $f$ are assumed to be corrupted. Any $k = f+1$ of them can recover $\qr$, but $f$ of them learn nothing about it.

$\Deal(\ctx, \qr)$ computes Shamir shares~\citep{shamir1979share} $(u_1, \dots, u_m)$ of $\qr$, byte by byte over $\mathrm{GF}(2^8)$, with a polynomial of degree at most $k-1$ for each byte. Its non-constant coefficients are not chosen freely, but read from $\XOF(\enc{\texttt{"coeff"}, \ctx, \qr})$, so the shares are a deterministic function of $\qr$. The commitment is
\begin{equation}
    \label{eq:commitment}
    \com = \Com(\ctx, \qr) = \Hash(\enc{\texttt{"commit"}, \ctx, h_1, \dots, h_m}),
    \qquad h_i = \Hash(\enc{\texttt{"share"}, \ctx, i, u_i})\,.
\end{equation}
In the random oracle model, $\com$ is binding, and $\com$, all the $h_i$ and any $f$ shares together hide $\qr$, because of its assumed high min-entropy.

\begin{algorithm}[t]
    \caption{Commitment with verifiable recovery, for $m = 3f+1$ custodians and $k = f+1$.}
    \label{alg:commitment}
    \SetKwFunction{FDeal}{Deal}
    \SetKwFunction{FCom}{Com}
    \SetKwFunction{FResolve}{Resolve}
    \SetKwProg{Fn}{Function}{:}{}
    \Fn{\FDeal{$\ctx, \qr$}}{
        $B \gets \XOF(\enc{\texttt{"coeff"}, \ctx, \qr})$\;
        \ForEach{byte $\qr[b]$ of $\qr$, in order}{
            $a_1, \dots, a_{k-1} \gets$ next $k-1$ bytes of $B$\;
            $u_i[b] \gets \qr[b] + a_1 i + \dots + a_{k-1} i^{k-1}$ for $i = 1, \dots, m$ \tcp*{in $\mathrm{GF}(2^8)$}
        }
        \Return{$(u_1, \dots, u_m)$}
    }
    \Fn{\FCom{$\ctx, \qr$}}{
        $(u_1, \dots, u_m) \gets$ \FDeal{$\ctx, \qr$}\;
        $h_i \gets \Hash(\enc{\texttt{"share"}, \ctx, i, u_i})$ for $i = 1, \dots, m$\;
        \Return{$\Hash(\enc{\texttt{"commit"}, \ctx, h_1, \dots, h_m})$}
    }
    \Fn{\FResolve{$\ctx, \com, \pi$}}{
        \If{$\pi = \qr$}{
            \textbf{if} \FCom{$\ctx, \qr$} $= \com$ \textbf{then} \Return{$\qr$} \textbf{else} \emph{fail}\;
        }
        parse $\pi$ as $(h_1, \dots, h_m)$ and $k$ shares $u_i$ of different custodians\;
        \emph{fail} unless $\com = \Hash(\enc{\texttt{"commit"}, \ctx, h_1, \dots, h_m})$ and $h_i = \Hash(\enc{\texttt{"share"}, \ctx, i, u_i})$ for each share\;
        $\qr' \gets$ interpolation of the $k$ shares at $0$\;
        \textbf{if} \FCom{$\ctx, \qr'$} $= \com$ \textbf{then} \Return{$\qr'$} \textbf{else} \Return{$\bot$}\;
    }
\end{algorithm}

\Cref{alg:commitment} specifies the three functions. Bytes are elements of $\mathrm{GF}(2^8)$, represented with the polynomial $x^8 + x^4 + x^3 + x + 1$, and $\bot$ is encoded as the empty string.

$\Resolve(\ctx, \com, \pi)$ opens the commitment, where $\pi$ is either $\qr$ itself or the list $(h_1, \dots, h_m)$ with $k$ shares. It \emph{fails} if $\pi$ does not match $\com$, in which case $\pi$ is simply ignored. If $\pi$ matches $\com$, but the shares are not those computed by $\Deal$, it returns the fixed symbol $\bot$.
The output $\bot$ is a public proof that the operator dealt inconsistent shares. Note that this output does not stop the draw, $\bot$ simply takes the place of $\qr$ in the derivation of the seed, so cheating gives the operator no advantage.

\paragraph{drand quicknet.}
drand~\citep{drand-docs} is both a software and a protocol to create distributed randomness beacons. The League of Entropy~\citep{league-of-entropy}, a consortium of independent companies, universities and other organizations, operates such a distributed randomness beacon using drand.
The members run a distributed key generation protocol that produces a group public key $\mathit{pk}$, while the corresponding secret key is shared among the nodes so that any $\theta$ of them, but no fewer, can produce valid signatures.
Its \emph{quicknet} network produces a new round every \num{3} seconds.
Round $R$ is produced at time
\begin{equation}
    \label{eq:round-time}
    \tR = t_{\mathrm{genesis}} + \SI{3}{\second} \cdot (R - 1),
\end{equation}
and consists of a threshold BLS signature~\citep{boneh2004short,boldyreva2003threshold} on the BLS12-381 curve,
\begin{equation}
    \sig_R = \mathit{sk} \cdot H_{\mathbb{G}_1}\big(\mathrm{SHA256}(R)\big) \in \mathbb{G}_1,
\end{equation}
where $R$ is encoded as a \num{64}-bit big-endian integer and $H_{\mathbb{G}_1}$ hashes to the group $\mathbb{G}_1$ as specified in RFC~9380~\citep{rfc9380}.
The randomness of round $R$ is defined as $\mathrm{SHA256}(\sig_R)$.
Anybody can verify $\sig_R$ against $\mathit{pk}$ with a pairing check.
\Cref{tab:quicknet} summarizes the parameters of quicknet.

Three properties of drand are essential for our protocol. First, BLS signatures are \emph{unique}, i.e., for a given public key and round there is exactly one valid signature. The beacon value of every future round is fixed as soon as $\mathit{pk}$ is fixed, and nobody, not even all the nodes together, can pick one valid value among several ones.
Second, as long as fewer than $\theta$ nodes pool their key shares, nobody can compute $\sig_R$. Third, the quicknet network is \emph{unchained}, i.e., the signature for round $R$ depends only on $R$, so the round used for a draw can be fixed months in advance.

Two consequences of the threshold design matter for our trust assumptions. First, predicting and blocking have different thresholds. With $n$ nodes, computing $\sig_R$ in advance requires $\theta$ key shares, but preventing its publication only requires $n - \theta + 1$ nodes to stay silent. For the values of \cref{tab:quicknet}, this is \num{11} nodes, fewer than $\theta = \num{12}$. Second, drand changes the set of nodes and the threshold through a \emph{resharing} ceremony that keeps $\mathit{pk}$, and hence all future beacon values, unchanged. The shares of the previous epoch must then be deleted, but nobody can verify that they were. Any coalition that collects $\theta$ shares of the \emph{same} epoch, at any point since the genesis of the network, can reconstruct $\mathit{sk}$ and compute all future rounds. The parties that $\mathcal{A}_{\mathrm{rb}}$ can corrupt are therefore all past and present node operators, not only the current ones. This does not affect source independence, which holds even if $\mathit{sk}$ is public, but it should be taken into account when assessing the protection offered by the beacon alone.

\begin{remark}[Disclosure]
    Since February 2025, the Lucerne University of Applied Sciences and Arts (HSLU) has been a member of the League of Entropy and operates one of the nodes of the quicknet network~\citep{hslu-loe-2025}.
    HSLU therefore holds one share of the secret key $\mathit{sk}$ and is one of the parties that a compromised beacon $\mathcal{A}_{\mathrm{rb}}$ would have to corrupt.
    Our protocol does not require trusting HSLU or any other member of the League of Entropy. By source independence (\cref{def:independence}), even a coalition of all past and present node operators learns nothing about the winning numbers unless it also controls the lottery operator or more than $f$ custodians.
\end{remark}

\begin{table}[t]
    \centering
    \begin{tabular}{@{}ll@{}}
        \toprule
        Parameter & Value \\
        \midrule
        Chain hash & \texttt{52db9ba70e0cc0f6eaf7803dd07447a1}\\
                   & \texttt{f5477735fd3f661792ba94600c84e971} \\
        Scheme & \texttt{bls-unchained-g1-rfc9380} \\
        Period & \SI{3}{\second} \\
        Genesis time & $1692803367$ (2023-08-23 15:09:27 UTC) \\
        Threshold $\theta$ & \num{12} out of $n = \num{22}$ nodes at launch~\citep{drand-quicknet} \\
        \bottomrule
    \end{tabular}
    \caption{Parameters of the drand quicknet network. All values except the threshold, together with the group public key $\mathit{pk}$, can be retrieved from any drand relay. For example, it is possible to fetch this information from the relay operated by HSLU at \texttt{https://drand.crypto-lab.ch/}. The threshold and the set of nodes change with every resharing ceremony, while $\mathit{pk}$ and the chain hash stay the same. The values in force at the time of the draw must be announced in Phase~0 (see \cref{subsec:description}).}
    \label{tab:quicknet}
\end{table}

\paragraph{Quantum random number generator.}
A QRNG produces random bits by measuring a quantum process whose outcome is intrinsically random, such as the detection of single photons after a beam splitter, the arrival times of photons, or the vacuum fluctuations of the electromagnetic field~\citep{herrero2017quantum,acin2016certified}.
Compared to classical hardware random number generators, the source of randomness is well understood and can be modeled from first principles, which allows a conservative estimate of the min-entropy of the raw output.
In our protocol, the QRNG must satisfy the usual requirements for entropy sources, such as continuous health tests~\citep{sp80090b}.
We do \emph{not} need to assume that the public trusts the QRNG. Its role is to protect the draw in the event that the beacon is compromised, and only the operator needs to trust it.
QRNGs are already used in practice to protect the beacon itself.
For example, the quicknet node operated by HSLU uses a QRNG from Crypta Labs to generate its secret key material during the distributed key generation (DKG) protocol of drand.
The output of the QRNG is not used directly, but mixed with randomness from the Linux kernel, so that the keys remain secure as long as at least one of the two sources is good, the same principle that underlies the protocol proposed in this paper. We also mix both sources in Phase 1 of our protocol (see \cref{subsec:description}).

\paragraph{Commitment certificate.}
Everybody must be able to verify that $\com$ was published before $\tR$, and that no other commitment was valid for the same draw. Timestamps alone do not achieve the latter. They prove that a commitment existed at a given time, but not that it was the only one, so a malicious operator could create many signed timestamps for different commitments and later show the most convenient one.

Uniqueness is guaranteed by the custodians. Custodian $i$ receives $u_i$ and $(h_1, \dots, h_m)$ confidentially, checks them against $\com$ and \cref{eq:commitment}, and signs $(\texttt{"ack"}, \ctx, \com, \hu)$, where $\hu$ is the hash of the list of unsold tickets defined in Phase~1. An honest custodian signs only before $t_c$, and at most one commitment for each $\ctx$. A \emph{certificate} for $\com$ consists of valid signatures from $2f+1$ different custodians. It implies that:
\begin{itemize}
    \item \emph{$\com$ is unique}, since two certificates share at least $2(2f+1) - m = f+1$ signers, so at least one honest custodian would have signed two commitments;
    \item \emph{$\com$ is recoverable}, since at least $(2f+1) - f = k$ honest custodians hold valid shares;
    \item \emph{$\com$ is timely}, since honest custodians do not sign after $t_c$.
\end{itemize}
Corrupted custodians cannot block an honest operator, since $m - f = 2f+1$ honest signatures are enough.

The certificate must be shown before $t_c$ at the theater and during the live broadcast. It can also be published somewhere online, e.g., at SELAE's website. In any case, we assume that this makes it public knowledge whether a certificate was shown by $t_c$, and for which $\com$. As additional evidence, the certificate is timestamped by several independent authorities~\citep{rfc3161} and anchored in a public ledger, such as with OpenTimestamps~\citep{opentimestamps}.

\subsection{Protocol description}
\label{subsec:description}

\begin{figure}[t]
    \centering
    \begin{tikzpicture}[
        x=0.83cm, y=1cm,
        event/.style={circle, fill=black, inner sep=1.5pt},
        lbl/.style={font=\small, align=center},
    ]
        \draw[-{Latex}, thick] (0,0) -- (15.8,0) node[right, font=\small] {time};
        \node[event] (setup) at (0.6,0) {};
        \node[event] (close) at (3.2,0) {};
        \node[event] (qrng)  at (5.4,0) {};
        \node[event] (com)   at (8.3,0) {};
        \node[event] (rR)    at (10.7,0) {};
        \node[event] (rev)   at (13.2,0) {};
        \node[event] (ver)   at (15.0,0) {};
        \node[lbl, above=4pt of setup] {setup:\\publish $R$, $\ctx$};
        \node[lbl, above=4pt of close] {$t_{\mathrm{close}}$\\sales close};
        \node[lbl, above=4pt of qrng]  {$t_0$\\run QRNG};
        \node[lbl, above=4pt of com]   {$t_c$\\certificate};
        \node[lbl, above=4pt of rR]    {$\tR = t^\ast$\\round $R$};
        \node[lbl, above=4pt of rev]   {$t_{\mathrm{rev}}$\\deadline};
        \node[lbl, above=4pt of ver]   {any time:\\verify};
        \draw[decorate, decoration={brace, amplitude=5pt, mirror}] (0.6,-0.25) -- (3.2,-0.25)
            node[midway, below=6pt, font=\small, align=center] {months};
        \draw[decorate, decoration={brace, amplitude=5pt, mirror}] (5.4,-0.25) -- (8.2,-0.25)
            node[midway, below=6pt, font=\small, align=center] {deal shares,\\custodians sign $\com$};
        \draw[decorate, decoration={brace, amplitude=5pt, mirror}] (8.4,-0.25) -- (10.6,-0.25)
            node[midway, below=6pt, font=\small] {$\geq \Delta$};
        \draw[decorate, decoration={brace, amplitude=5pt, mirror}] (10.8,-0.25) -- (13.2,-0.25)
            node[midway, below=6pt, font=\small, align=center] {operator\\reveals $\qr$};
        \draw[decorate, decoration={brace, amplitude=5pt, mirror}] (5.4,-1.5) -- (10.7,-1.5)
            node[midway, below=6pt, font=\small, align=center] {$\qr$ is secret (minutes)};
    \end{tikzpicture}
    \caption{Timeline of the protocol (not to scale). The beacon round $R$ is fixed months in advance, while the QRNG output is generated and committed to on the day of the draw, a few minutes before the beacon value for round $R$ is released. If the operator has not revealed $\qr$ by $t_{\mathrm{rev}}$, the custodians publish their shares.}
    \label{fig:timeline}
\end{figure}
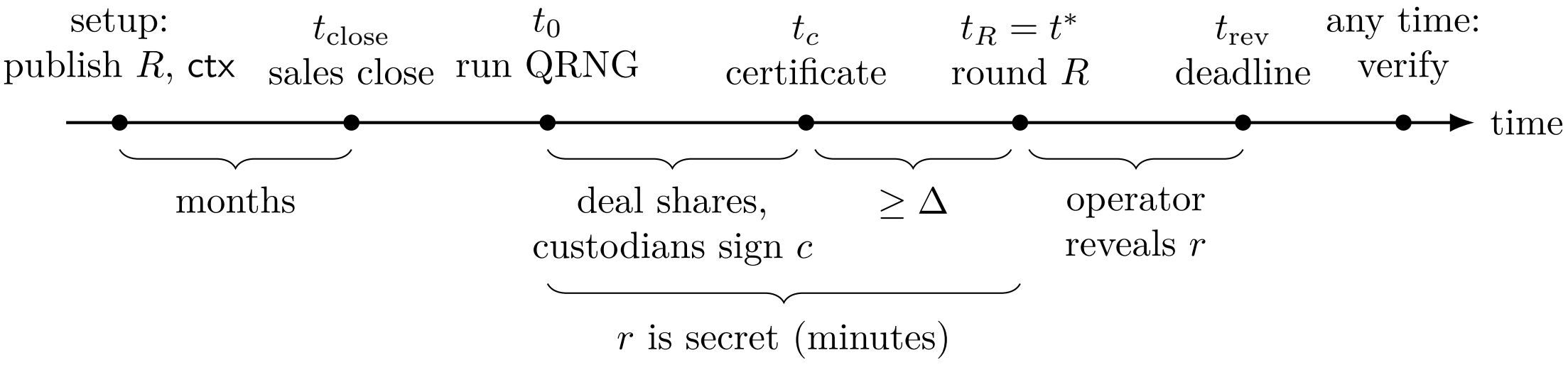

The protocol consists of six phases, shown in \cref{fig:timeline} and detailed below. We use the 2026 draw as an example, with times given in Central European Time (CET).

\paragraph{Phase 0: setup (months before the draw).}
When the official announcement of the draw is released, it includes: 1) the protocol version and a reference implementation of the sampling and verification algorithms; 2) the drand network to be used, identified by its chain hash and public key $\mathit{pk}$, together with its current nodes and threshold;
3) the target time $t^\ast$ and the corresponding round $R$, computed with \cref{eq:round-time}\footnote{For example, for the quicknet network, $t^\ast = $ 22 December 2026, 09:00 CET corresponds to round $R = \num{35041012}$.}; 4) the time $t_{\mathrm{close}}$ at which sales close and the time $t_c$ by which the commitment will be published, with $t_{\mathrm{close}} < t_c \leq \tR - \Delta$; 5) the exact value of the safety margin $\Delta$; 6) the custodians, their public keys $\mathit{pk}_1, \dots, \mathit{pk}_m$ and the threshold $f$; 7) the deadline $t_{\mathrm{rev}} > \tR$ for the operator to reveal $\qr$; 8) a short list of later backup rounds, each with its own $t_c$ and $t_{\mathrm{rev}}$, subject to the same conditions; 9) a deadline $t_{\mathrm{cancel}}$, several days after the last backup round, at which the draw is cancelled and all tickets are refunded if the beacon value is still not public; and 10) the context string
\begin{equation}
    \ctx = \enc{\texttt{"ES-XMAS-LOTTERY/v1"}, 2026, \text{chain hash}, R, t_c, f, (\mathit{pk}_1, \dots, \mathit{pk}_m), \Nnum, P}.
\end{equation}
It is important to note that $R$ is fixed before any randomness is generated. Neither the operator nor the randomness beacon can later choose which round is used.

\paragraph{Phase 1: fresh local randomness (minutes before the draw).}
At time $t_0 > t_{\mathrm{close}}$, once the list $U$ of unsold décimos (number, series and fraction) has been closed and already during the live broadcast, the operator computes $\hu = \Hash(\enc{\texttt{"unsold"}, \ctx, U})$ and fetches from the QRNG a raw bit string $\qr_1$ whose min-entropy is at least $\lambda = \num{256}$ bits according to a conservative model of the device. For example, for a source with a certified min-entropy rate above $1/8$, it is more than enough for $\qr_1$ to be a bitstring from the QRNG of length \num{4096}. The operator also takes $\lambda$ bits $\qr_2$ from the random number generator of the operating system, and sets $\qr = \qr_1 \concat \qr_2$. In this way, $\qr$ has enough min-entropy as long as at least one of the two generators is good. The operator computes the shares $(u_1, \dots, u_m) = \Deal(\ctx, \qr)$ and the commitment $\com = \Com(\ctx, \qr)$ as in \cref{alg:commitment}, and hands $u_i$ and $(h_1, \dots, h_m)$ to custodian $i$ in person.\footnote{Ideally, custodians are on-site during the draw to receive the shares in person since we assume these shares are initially confidential. If this is not logistically possible, they can be sent over a secure channel (see \cref{sec:conclusions} for further discussion).}.

\paragraph{Phase 2: commitment.}
The custodians check their shares and sign. The operator publishes $\com$, $\hu$, $(h_1, \dots, h_m)$ and the certificate before $t_c$. Since the prizes of unsold tickets are not paid, $\hu$ must be fixed while nobody can know the outcome. Otherwise, the operator could later declare a winning ticket unsold, and every other check would still pass. The shares themselves remain secret. After $t_c$, the operator cannot change $\qr$ anymore. Right after $t_c$, the custodians sign their decisions. If no certificate has been shown by $t_c$, this attempt is void, and the draw is repeated with fresh randomness and the next backup round. This decision is final and is taken before $\tR$, when an adversary that controls only one of the two sources knows nothing about the outcome. Once a certificate has been shown, there is no repetition. If all the backup rounds are used up without a certificate, the draw is cancelled and all tickets are refunded. Note that $\qr$ is generated \emph{fresh}, after ticket sales are closed and only $\Delta$ before it is used\footnote{A concrete instantiation of this protocol should aim to reduce the value of $\Delta$ as much as possible, in order to minimize the window during which it could be leaked, while keeping it large enough so it can be executed in practice.}.

\paragraph{Phase 3: beacon.}
At time $\tR$, the drand quicknet network releases $\sig_R$. The operator retrieves it from a few independent drand relays and verifies it against $\mathit{pk}$. If $\sig_R$ is late, everybody waits for it, and no other round is used. If it is still not public at $t_{\mathrm{cancel}}$, the draw is cancelled, all tickets are refunded, and $\qr$ is never revealed, not even if $\sig_R$ appears later.

\paragraph{Phase 4: reveal and derivation.}
After verifying $\sig_R$, and not before $\tR$, the operator reveals $\qr$. A valid $\sig_R$ that is published before $\tR$ shows that the beacon is compromised. The operator must still wait until $\tR$, since revealing $\qr$ would make the outcome known too early. If the operator has not revealed $\qr$ by the deadline $t_{\mathrm{rev}}$ of the round in use, or as soon as a valid $\sig_R$ is public if this happens later, the custodians publish their shares. Once a certificate has been shown and $\sig_R$ is public, the draw is never cancelled, not even if neither $\qr$ nor $k$ valid shares are published (see \emph{Recovery failure} in \cref{subsec:practical}). There is one exception. If $\sig_R$ only becomes public less than $\Delta$ before $t_{\mathrm{cancel}}$, the operator and the custodians first wait until $t_{\mathrm{cancel}}$ has passed and it is clear that the draw has not been cancelled. In this way, $\qr$ is never revealed in a draw that may still be cancelled. In both scenarios, anybody can compute $\qr^\ast = \Resolve(\ctx, \com, \pi)$, the seed
\begin{equation}
    \label{eq:seed}
    \seed = \Hash\big(\enc{\texttt{"seed"}, \ctx, \com, \qr^\ast, \sig_R}\big),
\end{equation}
and the outcome $\out = \Sample(\seed)$ using \cref{alg:sample}.
The outcome was already fixed at $t_c$, but only now can it be computed.
At this point, this output is both public and fixed. The ceremony can then proceed, with the children of San Ildefonso singing the \num{1807} pairs $(w_{\rho(j)}, P_{\rho(j)})$ for $j = 0, 1, \dots, \Mprz-1$, although by then anybody can already compute the complete list (see \cref{subsec:practical}).

\paragraph{Phase 5: publication.}
After the draw, the operator publishes the transcript
\begin{equation}
    T = \big(\ctx, \com, \hu, \cert, \sig_R, \pi, U\big)\,,
\end{equation}
together with the evidence that it was shown by $t_c$, $\pi$ is the opening of $\com$, i.e., $\qr$ or the recovered shares, and $U$ is the list of unsold tickets. With $U$ public, every player can check that their own décimo is not listed.

\begin{algorithm}[t]
    \caption{$\Sample(\seed)$: derivation of the outcome from the seed.}
    \label{alg:sample}
    \SetKwFunction{UniformInt}{UniformInt}
    \SetKwProg{Fn}{Function}{:}{}
    \KwIn{seed $\seed \in \{0,1\}^{256}$}
    \KwOut{outcome $\out = (w, \rho)$}
    $S \gets \XOF(\enc{\texttt{"sample"}, \seed})$ \tcp*{stream of pseudorandom bytes}
    \Fn{\UniformInt{$n$}}{
        \Repeat{$x < 2^{32} - (2^{32} \bmod n)$}{
            $x \gets$ next \num{4} bytes of $S$, as a big-endian integer
        }
        \Return{$x \bmod n$} \tcp*{rejection sampling, exactly uniform in $[n]$}
    }
    $A \gets (0, 1, \dots, \Nnum - 1)$\;
    \For(\tcp*[f]{partial Fisher--Yates shuffle}){$i \gets 0$ \KwTo $\Mprz - 1$}{
        $j \gets i + \UniformInt{$\Nnum - i$}$\;
        swap $A_i$ and $A_j$\;
        $w_i \gets A_i$ \tcp*{number $w_i$ receives prize $P_i$}
    }
    $\rho \gets (0, 1, \dots, \Mprz - 1)$\;
    \For(\tcp*[f]{order of the ceremony}){$i \gets \Mprz - 1$ \KwTo \num{1}}{
        $j \gets \UniformInt{$i + 1$}$\;
        swap $\rho_i$ and $\rho_j$\;
    }
    \Return{$(w, \rho)$}
\end{algorithm}

\begin{algorithm}[t]
    \caption{$\Verify(\mathsf{pp}, T, \out)$: public verification of a draw.}
    \label{alg:verify}
    \KwIn{public parameters $\mathsf{pp}$ announced in Phase 0, including $\mathit{pk}$, $R$, $t_c$, $t_{\mathrm{cancel}}$, $\Delta$, $f$ and $(\mathit{pk}_1, \dots, \mathit{pk}_m)$; transcript $T = (\ctx, \com, \hu, \cert, \sig_R, \pi, U)$; claimed outcome $\out$}
    \KwOut{\emph{accept} or \emph{reject}}
    check that $\ctx$ matches $\mathsf{pp}$ and that $t_c \leq \tR - \Delta$\;
    check that $\cert$ contains valid signatures on $(\texttt{"ack"}, \ctx, \com, h_U)$ from at least $2f+1$ different custodians, and that $h_U = \Hash(\enc{\texttt{"unsold"}, \ctx, U})$\;
    check that this certificate was shown by $t_c$, and that all previous attempts, if any, were void \tcp*{relies on (A4)}
    check that $\sig_R$ is the canonical encoding of a valid BLS signature on round $R$ under $\mathit{pk}$\;
    check that $\sig_R$ was public by $t_{\mathrm{cancel}}$ \tcp*{relies on (A4)}
    $\qr^\ast \gets \Resolve(\ctx, \com, \pi)$, and \emph{reject} if it fails\;
    $\seed \gets \Hash(\enc{\texttt{"seed"}, \ctx, \com, \qr^\ast, \sig_R})$\;
    check that $\out = \Sample(\seed)$, that the official list of prizes, including the derived prizes, matches $\out$, and that the unpaid prizes are exactly those of the tickets in $U$\;
    \Return{\emph{accept} if all checks pass, \emph{reject} otherwise}
\end{algorithm}

\subsection{Security analysis}
\label{subsec:security}

We now argue that the protocol satisfies the properties of \cref{sec:properties}.
We give proof sketches in the random oracle model. A concrete instantiation of the protocol should include a full proof including concrete bounds after fixing all the parameters.

\begin{proposition}[Uniform sampling]
    \label{prop:sampling}
    If $\seed$ is uniformly distributed and $\XOF$ is modeled as a random oracle, then $\Sample(\seed)$ is computationally indistinguishable from an output from $\Out$ chosen uniformly at random.
\end{proposition}

\begin{proof}[Proof sketch]
    If the stream $S$ were a sequence of truly uniform bytes, \texttt{UniformInt} would return exactly uniform integers thanks to rejection sampling, and the Fisher--Yates shuffle~\citep{durstenfeld1964algorithm,knuth1997art} would output an exactly uniform outcome.
    A distinguisher between $\Sample(\seed)$ and a uniform outcome can therefore be used as a distinguisher between the output of the $\XOF$ on a random input and a uniform string, which in the random oracle model succeeds only with probability at most $q/2^{256}$ after $q$ queries $\enc{\texttt{"sample"}, \seed}$.
\end{proof}

Note that the outcome is uniform in the computational sense only. There are at most $2^{256}$ seeds, while $\abs{\Out} > 2^{\num{46940}}$, so most outcomes are never produced. This is always the case when the outcome is derived from a short seed, and is irrelevant in practice, since no efficient observer can tell the difference. In particular, the marginal distribution of every individual prize is statistically indistinguishable from uniform.
The rejection probability of \texttt{UniformInt} is below $\Nnum/2^{32} < \num{2.4e-5}$ per call, so \cref{alg:sample}, which makes $2\Mprz - 1 = \num{3613}$ calls, reads only about \SI{14}{\kilo\byte} of the stream $S$.\footnote{The rejection step avoids a small bias. If \texttt{UniformInt} returned $x \bmod n$ for every \num{4}-byte integer $x$, the smallest residues would be slightly more likely whenever $n$ does not divide $2^{32}$. For example, for $n = \num{100000}$, each of the numbers from \num{0} to \num{67295} would be obtained from \num{42950} values of $x$, but each of the remaining ones from only \num{42949}. \Cref{alg:sample} therefore discards every $x \geq 2^{32} - (2^{32} \bmod n)$. This threshold is a multiple of $n$, so all residues are equally likely among the accepted values.}

\paragraph{Trust assumptions.}
The propositions below refer to the following assumptions:
\begin{itemize}
    \item[(A1)] \emph{Beacon:} (a) \emph{safety:} no coalition holds $\theta$ key shares of the same epoch, counting all epochs since the genesis of the network, and (b) \emph{liveness:} $\sig_R$ becomes public well before $t_{\mathrm{cancel}}$, i.e., fewer than $n - \theta + 1$ nodes fail or withhold their partial signatures for that long. Unpredictability only needs (a). Part (b) only matters for cancellation.
    \item[(A2)] \emph{Operator:} the operator is honest, $\qr$ has min-entropy at least $\lambda$, and $\qr$ stays secret until it is revealed.
    \item[(A3)] \emph{Custodians:} at most $f$ of the $m = 3f+1$ custodians are corrupted.
    \item[(A4)] \emph{Broadcast:} it is public knowledge whether a certificate $\cert$ was shown by $t_c$ and, if so, for which commitment $\com$. If there were several, only the first one counts. It is also public knowledge whether a valid $\sig_R$ was public by $t_{\mathrm{cancel}}$.
\end{itemize}
Not all assumptions need to be satisfied simultaneously. The draw is uniform and unpredictable under (A3), (A4) and \emph{at least one} of (A1) and (A2).

\Cref{tab:assumptions} summarizes what remains when some of them fail. It also shows why the custodians cannot replace the beacon. They protect the draw against an operator that aborts, but if the operator and the custodians collude, it is only the beacon that prevents them from knowing the outcome before $\tR$.

\begin{table}[t]
    \centering\small
    \begin{tabular}{@{}lcccl@{}}
        \toprule
        Assumptions that fail & Fixed & Uniform & Unpredictable & What the adversary can do \\
        \midrule
        none & yes & yes & yes & delay the draw \\
        (A2) & yes & yes & yes & delay the draw, or cancel it blindly \\
        (A1) & yes & yes & yes & delay the draw, or cancel it blindly \\
        (A3) & yes & yes & yes & block the certificate \\
        (A2) and (A3) & yes & yes$^\dagger$ & yes & withhold $\out^\ast$ after seeing it \\
        (A1) and (A3) & yes & no & no & learn $\out^\ast$ early, void or cancel \\
        (A1) and (A2) & yes & no & no & choose $\qr$ to obtain a given winner \\
        \bottomrule
    \end{tabular}
    \caption{Properties that remain when some of the trust assumptions fail, always under (A4). \emph{Fixed} means that at most one outcome can be accepted once a certificate has been shown, and \emph{unpredictable} means until time $\tR$. An adversary cancels the draw \emph{blindly} if it must decide without any information about the outcome. $^\dagger$Only if the draw is never cancelled once a certificate has been shown and $\sig_R$ is public. Otherwise, the adversary can cancel the draw after seeing the outcome, which gives it a free option (see \emph{Recovery failure} in \cref{subsec:practical}).}
    \label{tab:assumptions}
\end{table}

\begin{proposition}[Determined outcome]
    \label{prop:determined}
    Under (A3) and (A4), the protocol has a determined outcome, even if the operator and the beacon are both corrupted.
\end{proposition}

\begin{proof}[Proof sketch]
    By (A4), everybody agrees on which attempt counts, and by (A3) its certificate $\cert$ is for a unique $\com$ that at least $k$ honest custodians can open. Let $\qr^\ast$ be the output of $\Resolve$ on the shares of $k$ of them, and let $\out^\ast$ be the outcome derived from $\qr^\ast$ and $\sig_R$, which is unique. We show that every opening that does not fail gives $\qr^\ast$. Suppose that some opening gives $\qr' \neq \bot$. Then $\Com(\ctx, \qr') = \com$ and, since $\Hash$ is collision resistant, every share that opens one of the $h_i$ is the corresponding share in $\Deal(\ctx, \qr')$. Any $k$ such shares interpolate to $\qr'$, so every other opening also gives $\qr'$. Otherwise, every opening gives $\bot$. An adversary that makes $q$ queries breaks this argument with probability at most of order $q^2/2^{256}$. Finally, the honest custodians can publish their shares without the operator, which gives the second condition of \cref{def:determined}.
\end{proof}

\begin{proposition}[Security against a compromised beacon]
    \label{prop:beacon-compromised}
    Under (A2), (A3) and (A4), the protocol is uniform, and unpredictable until $\qr$ is revealed, which never happens before $\tR$, against $\mathcal{A}_{\mathrm{rb}}$, even if $\mathcal{A}_{\mathrm{rb}}$ knows the full secret key of the randomness beacon and controls $f$ custodians.
\end{proposition}

\begin{proof}[Proof sketch]
    $\sig_R$ is a deterministic function of $\mathit{sk}$ and $R$, both fixed before $\qr$ was generated. The adversary may learn it arbitrarily early, but cannot make it depend on $\qr$. Before the reveal, the adversary knows $\com$, $(h_1, \dots, h_m)$, the signatures of the custodians and at most $f = k-1$ shares. Unless it queries a random oracle on an input that determines $\qr$, the coefficients of the polynomial are uniform, so these shares are independent of $\qr$, and the remaining $h_i$ and $\com$ are independent uniform strings. Given $k-1$ shares, every other share determines $\qr$, so each query tests at most one candidate for $\qr$, and $q$ queries succeed with probability at most $q \cdot 2^{-\lambda}$. Otherwise $\seed$ is uniform given the view of the adversary, and the claim follows from \cref{prop:sampling}. Void attempts do not help, since they use independent randomness and are decided without knowledge of $\qr$. If the beacon releases $\sig_R$ early, the honest operator still waits until $\tR$, and the honest custodians until $t_{\mathrm{rev}} > \tR$, so $\qr$ remains secret until $\tR = t^\ast$. A compromised beacon can also release $\sig_R$ late or never, which delays the draw or cancels it. It has to do so blindly, since $\qr$ is revealed only once it is clear that the draw will not be cancelled (see \cref{subsec:practical}).
\end{proof}

\begin{proposition}[Security against a malicious operator]
    \label{prop:operator-malicious}
    Under (A1), (A3) and (A4), the protocol is uniform and unpredictable until $\tR$ against $\mathcal{A}_{\mathrm{op}}$, even if $\mathcal{A}_{\mathrm{op}}$ controls $f$ custodians.
\end{proposition}

\begin{proof}[Proof sketch]
    The operator may choose $\qr$ arbitrarily and deal inconsistent shares. However, by \cref{prop:determined}, $\com$ and $\qr^\ast$ are fixed at $t_c \leq \tR - \Delta$. By the security of threshold BLS signatures~\citep{boldyreva2003threshold}, the operator cannot compute $\sig_R$ before $\tR$, and therefore cannot query the random oracle on the input of \cref{eq:seed}, except with negligible probability. Hence $\seed$, and by \cref{prop:sampling} also $\out^\ast$, is indistinguishable from uniform given $\View_{\mathcal{A}_{\mathrm{op}}}(t)$ for all $t < \tR$. For the same reason, the decision to let an attempt become void, which is taken before $\tR$, is independent of its outcome. By (A1), $\sig_R$ is public before $t_{\mathrm{cancel}}$, so the operator cannot decide to cancel a draw once a certificate has been shown. It can still force one by letting all the attempts become void, but each of these decisions is taken without any information about the corresponding outcome. After $\tR$ the operator knows $\out^\ast$ but, by \cref{prop:determined}, it can neither change it nor prevent its publication.
\end{proof}

\begin{proposition}[Public verifiability]
    \label{prop:verifiability}
    Under (A3) and (A4), the protocol is publicly verifiable in the sense of \cref{def:verifiability} with the algorithm $\Verify$ of \cref{alg:verify}.
\end{proposition}

\begin{proof}[Proof sketch]
    Correctness is immediate. Uniqueness is the first condition of \cref{def:determined}, which holds by \cref{prop:determined}. Soundness holds by construction, since an accepted outcome is $\Sample(\seed)$, where $\seed$ is computed from a commitment certified by $t_c \leq \tR - \Delta$ and from the unique beacon value of a round fixed in Phase 0.
\end{proof}

Two checks of \cref{alg:verify} cannot rely on the transcript alone. An operator could omit from $T$ that a certificate was shown in an earlier attempt, or that $\sig_R$ was published too late. The evidence that $\cert$ was shown by $t_c$ helps, but these checks ultimately rely on public knowledge, i.e., on (A4). In practice, a verifier compares $\com$ and the number of the attempt with what was shown during the live broadcast, of which there are many independent recordings.

Together, \cref{prop:beacon-compromised,prop:operator-malicious} show that the protocol is source independent. The network adversary $\mathcal{A}_{\mathrm{net}}$ does not change this. The outcome depends only on $\com$, $\qr^\ast$ and $\sig_R$, so it can only delay messages, or make an attempt void before $\tR$, when nobody who controls only one of the two sources knows the outcome. The dangerous case would be a malicious operator who obtains $\sig_R$ at $\tR$, dislikes the outcome, and colludes with $\mathcal{A}_{\mathrm{net}}$ to hide $\sig_R$ from the public until $t_{\mathrm{cancel}}$. This is excluded by (A1), which requires $\sig_R$ to become public before $t_{\mathrm{cancel}}$, and it is another reason why this deadline should be in the order of days and not minutes (see also \cref{subsec:practical}).

Verifiers can check that the outcome was correctly derived, and that it was fixed before the beacon value was published. Therefore, if the randomness beacon is honest, they are convinced that nobody, including the operator, could predict the winners before $\tR$. Verifiers, however, cannot check that $\qr$ was truly random or that it remained secret until it was revealed. Protection against a compromised beacon relies entirely on the honesty of the operator and of all but $f$ custodians, which cannot be verified a posteriori. This asymmetry is not avoidable since the operator's secret can always be leaked without leaving any trace. However, this is enough to greatly reduce the incentive to attack the randomness beacon. An external adversary who compromises the beacon, but corrupts neither the operator nor more than $f$ custodians, does not get any advantage.

\subsection{Practical considerations}
\label{subsec:practical}

\paragraph{Denial of service.}
An adversary may try to prevent the publication of $\sig_R$, either by attacking the drand nodes or the relays that distribute the beacon. Since $\sig_R$ is unique, such an attack cannot change the outcome. It can only delay the draw or, if it lasts until $t_{\mathrm{cancel}}$, force its cancellation. To make such delays unlikely, the operator should retrieve $\sig_R$ from several independent relays. Most importantly, the rules of the draw must \emph{not} include a fallback procedure that produces a different outcome if the beacon is unavailable (e.g., by falling back to a different round), since this would give an adversary able to cause the delay a choice between two outcomes, and would bring back the incentive to attack the network.

However, the rules must say what happens if $\sig_R$ is never published, for example because the beacon is compromised, or because the network is discontinued after $R$ has been announced. Otherwise, the draw would remain undecided forever. Cancelling the draw at $t_{\mathrm{cancel}}$ and refunding all tickets is safe because it gives no choice between outcomes. An adversary who compromises only the beacon does not know $\qr$ and must decide blindly, and a malicious operator cannot stop an honest beacon. The deadline should be in the order of days and no minutes, so that a temporary attack on the network is not enough to easily cancel a draw. A network adversary can still disrupt the draw, but a cancellation benefits no one financially. Even without this financial incentive, an attacker could have political motives, e.g., protesting against Spain's foreign policy. It would therefore be in the lottery organizer's interest to fund the randomness beacon in order to make make it more resilient against network attacks.

\paragraph{Aborts and recovery.}
After $\tR$, a malicious operator learns the outcome before anybody else. It could, in principle, claim a technical failure and restart the draw if it does not like the result. Without further measures, this would give it the power to choose between several outcomes. This is the classical problem of fairness in coin flipping~\citep{cleve1986limits}, and it cannot be solved by cryptography alone between two parties. We address it with a third group of parties, the custodians. By \cref{prop:determined}, once the certificate has been shown, the outcome is determined, and the operator can neither change it nor prevent its publication, even if it dealt inconsistent shares. The price is an additional assumption, (A3). If more than $f$ custodians collude with the operator, they can block the recovery, and if they collude with a compromised beacon, they learn the outcome early (see \cref{tab:assumptions}). The custodians should therefore be institutions with no common interests, e.g., notaries, public auditors and consumer associations. They should not operate nodes of the beacon, since (A1) and (A3) could then fail together. This excludes all members of the League of Entropy, including HSLU. Moreover, since the shares are delivered in person, all the custodians are in the same place shortly before the draw, so their failures are not independent. A single incident at the theater, such as an evacuation, a power cut or a hidden camera, could affect more than $f$ of them at once. Each custodian should therefore check and store its share on its own equipment, not provided by the operator, and be able to publish it from outside the theater. In addition, the whole process takes place live, in front of the audience and with a live broadcast, and the reveal happens a few seconds after $\tR$, which makes any irregularity immediately visible. An alternative to the custodians would be to timelock encrypt $\qr$ to a later drand round with tlock~\citep{gailly2023tlock}. However, an adversary who compromises the randomness beacon would be able to decrypt $\qr$ early, too. This would break the independence from the beacon that motivates our protocol. Timed commitments~\citep{boneh2000timed} do not have this problem, since anybody can open them without the beacon after a long sequential computation. However, the operator would have to prove that the commitment can be opened in this way, the computation would have to take longer than the time between the commitment and $\tR$ even on the fastest hardware, and the original construction, based on factoring, is not secure against quantum adversaries.

\paragraph{Recovery failure.}
The custodians guarantee recovery only under (A3). If the operator colludes with $f+1$ custodians, it can obtain a certificate with only $f$ honest signers, since $(f+1) + f = 2f+1$, and give valid shares only to them. The honest custodians then hold $f < k$ shares, and $\qr$ cannot be recovered without the coalition, which learns the outcome at $\tR$ and can decide whether to release it. The rules must be explicit about what happens in this case, because e.g., cancelling the draw, would not be fair. If the draw were cancelled and all tickets refunded, the coalition would hold a \emph{free option}. Any tickets it holds would keep their prizes when the outcome is favorable and would be refunded otherwise, so its expected return would be above of any other player. The rules should therefore state that, once a certificate has been shown and $\sig_R$ is public, the draw is never cancelled and the outcome is $\out^\ast$, whenever it becomes computable. This turns an abort into a delay, which only harms the coalition's reputation, and keeps \cref{def:uniformity} intact, since $\out^\ast$ is fixed by the certificate. The thresholds can also be chosen differently. If a certificate requires $\tau$ signatures, uniqueness needs $2\tau - m \geq f+1$ and liveness against $f$ corrupted custodians needs $\tau \leq m - f$. Recovery against an operator that colludes with $f'$ custodians needs $\tau - f' \geq k$. With $\tau = 2f+1$, as above, this tolerates $f' = f$. Requiring the signatures of all $m$ custodians would tolerate $f' = 2f$, at the price that a single absent or corrupted custodian voids the attempt. This is safe, since voiding is decided before $\tR$, but would make cancellations more likely, which might not be acceptable for the Spanish Christmas Lottery but it might for other smaller lotteries.

\paragraph{Choice of $\Delta$ and clock synchronization.}
The margin $\Delta$ between the publication of $\com$ and the release of $\sig_R$ must be large enough to absorb clock differences and publication delays, so that the publication of $\com$ can be unambiguously ordered before $\tR$, but short enough to limit the time during which $\qr$ is only protected by the operator. A margin of a few minutes seems appropriate when the commitment is shown on live television, since the signatures of the custodians already certify that $\com$ was fixed before $t_c$. Anchoring the certificate in a public ledger may take longer than $\Delta$. It is only additional evidence, and the draw does not need to wait for it.

\paragraph{The ceremony.}
The protocol does not require changing the visible part of the draw. The drums could still rotate and the children of San Ildefonso could still sing the numbers and prizes, in the order given by $\rho$, but the numbers would come from a verified computation rather than from the drums. This has an important limitation. Once $\qr$ is revealed, a few seconds after $\tR$, anybody can compute all the winning numbers, so e.g., a mobile application could show the complete list before the first ball is sung. The ceremony would still be a celebration, but without the suspense of the current draw for those who choose to look. The protocol could be modified to reveal the winning numbers progressively, by deriving each extraction from its own randomness beacon round, but this would make the protocol considerably more complex. If $\qr$ were revealed at the start, only the beacon would protect the extractions that are still to come. Otherwise, the commitment, the shares and the recovery would have to work separately for each extraction. The loss of suspense would be, by far, the most noticeable change from the current draw. Whether Spaniards are ready to accept this change, and how the draw should be presented so that it is understood by everybody, are important questions that go beyond the scope of this paper. The drums with the wooden balls could also be kept just for the live show. This would not make the protocol more secure, but it would not make it less secure either, as long as their result never enters the seed. If it did, anybody able to manipulate the drums after $\sig_R$ is known would be able to influence the outcome.

\paragraph{Implementation.}
The verification algorithm is simple and can be implemented in a few hundred lines of code in any language with a BLS12-381 library.
Independent implementations, for example a web page or a mobile application that anybody can use to check the official list of prizes, would allow millions of players to verify the draw themselves.

\section{Conclusions}
\label{sec:conclusions}

The Spanish Christmas Lottery distributes thousands of millions of euros every year based on a physical process that the public cannot verify. Our analysis of the winning numbers from 2011 to 2025 shows no evidence of bias, but statistical tests can only rule out gross manipulations of the drums. In particular, they say nothing about whether the winning numbers were known to someone in advance. We have formalized the properties that a fair draw should have, namely uniformity, unpredictability and public verifiability, and we have proposed a protocol that achieves them by combining randomness from the drand quicknet beacon with fresh randomness from a local QRNG. The protocol produces a short transcript that, together with the commitment shown during the live broadcast, enables anyone to verify the whole outcome of the draw a posteriori. The outcome is uniform and unpredictable as long as at least one of the two sources of randomness is honest, and so are more than two thirds of the custodians. Even a complete compromise of the drand network gives no advantage to an adversary who does not also control the lottery operator or more than $f$ custodians. This is by design. Given the amounts at stake, it is important to reduce as much as possible the incentive to hack, bribe or take down the randomness beacon in order to profit from the lottery. The protocol can be applied, with minimal changes, to any other lottery draw.

We conclude by listing some limitations of our proposal and open problems.

\paragraph{Post-quantum security.}
drand relies on BLS signatures on elliptic curves, whose security is based on the hardness of the discrete logarithm problem, which can be solved efficiently by a quantum computer using Shor's algorithm~\citep{shor1997polynomial}. A quantum adversary could compute the secret key of the beacon from its public key and, therefore, the beacon values of all future rounds. This is not a threat today, since no quantum computer of the required size exists, and even then our protocol would degrade gracefully. Such a quantum adversary is an instance of $\mathcal{A}_{\mathrm{rb}}$, and by \cref{prop:beacon-compromised} the outcome would remain unpredictable thanks to the local QRNG. This requires that $\qr$ is never protected by quantum-vulnerable cryptography. In our protocol the commitment uses only hash functions, and the shares are delivered in person. If they were sent over a network instead, they would have to be encrypted with a post-quantum scheme, and the custodians should in any case use post-quantum signatures. However, the public verifiability of unpredictability, which relies on the beacon, would be lost.
Moreover, past draws would remain verifiable, since signatures are unique and a quantum adversary cannot change the beacon values of past rounds, but the claim that these values were unpredictable at the time would rest on the assumption that no large quantum computer existed at that time. Future versions of the protocol should therefore migrate to a quantum-safe randomness beacon.
This is an open problem in itself. drand's design relies crucially on the uniqueness and the non-interactive threshold aggregation of BLS signatures, and no post-quantum signature scheme with comparable properties is known. The standardized post-quantum signature schemes~\citep{fips204} are not unique, and naive threshold variants would allow the signers to bias the beacon.
Constructing efficient post-quantum distributed randomness beacons, for example based on lattice-based verifiable random functions or on hash-based commit-reveal schemes with bias-resistance, is an open research topic.
The other components of the protocol are easier to protect. Hash-based commitments are secure against quantum adversaries. Timestamping evidence used to prove that the commitment was published before $\tR$ should also rely on post-quantum signatures, or on hash-based ledgers.

\paragraph{Verifiable local randomness.}
In our protocol, the quality of the QRNG cannot be verified by the public.
Device-independent randomness generation, which certifies randomness through the violation of a Bell inequality without trusting the devices~\citep{pironio2010random,acin2016certified,bierhorst2018experimentally}, could make the quality of the local randomness verifiable, at least by the operator and independent auditors.
However, a Bell test needs random measurement settings to begin with. Randomness amplification addresses this circularity with an imperfect source and a two-source extractor, but usually assumes that the inputs of the extractor are (conditionally) independent, which is hard to justify in practice.
Sandfuchs, Ferradini and Renner~\citep{sandfuchs2025randomness} recently showed that it is enough for the two inputs to be produced by \emph{causally independent processes}, even if these act on a correlated or entangled state, as long as each of them produces enough entropy. Unlike the independence of states, this can be enforced physically, by spacelike separation.
For a lottery draw, the single QRNG could be replaced by two devices running simultaneously in distant cities, and using the output of the extractor as $\qr_1$. Auditors could then check where and when each string was generated, instead of having to argue that the devices are uncorrelated.
The min-entropy of each string must still be bounded, with a model of the device or a Bell violation, and at least one string would have to be sent confidentially to the venue.
Finally, the public would only see classical data that a malicious operator could have fabricated, and even a certified source of randomness cannot prove that its output was kept secret until the reveal.

\paragraph{More sources of randomness.}
Source independence protects against an adversary that controls either the beacon or the operator, but not both.
A natural extension is to allow several independent parties, such as consumer associations, universities, other public bodies, or even the public in the spirit of \emph{unicorn}~\citep{lenstra2017trustworthy}, to contribute their own committed randomness, so that the outcome is unpredictable as long as any one of them is honest.
The challenge is to do so while preventing the last party to reveal from aborting selectively, which requires careful use of recovery mechanisms, publicly verifiable secret sharing, or delay functions~\citep{boneh2018verifiable}.

\paragraph{Liveness without trusted custodians.}
Our protection against aborts relies on at most $f$ of the $3f+1$ custodians being corrupted, and on the public nature of the ceremony. Reducing these assumptions, without reintroducing a dependence on the randomness beacon (e.g., by using time-lock encryption), remains an open question. Timed commitments~\citep{boneh2000timed} are a candidate, with the limitations discussed in \cref{subsec:practical}.

\paragraph{Money laundering.}
A fair draw does not ensure that prizes go to the people who bought the winning tickets by chance. A wealthy adversary can buy winning tickets from their original owners after the draw, or buy enough tickets to guarantee a big prize, and use the prizes to launder money (\cref{rem:wealthy}). Our protocol does not solve this problem. Addressing it requires legal and administrative measures rather than better randomness or public verifiability.

\paragraph{Suspense of the ceremony.}
In our protocol all the winning numbers become public at once, before the first one is sung, whereas today they are revealed one by one over about four hours. Revealing them progressively, without weakening the security against a compromised beacon or an operator that aborts, requires a commitment and a recovery mechanism that work separately for each extraction (see \cref{subsec:practical}). We leave the design of such a protocol for future work.

\paragraph{Adoption.}
Finally, the protocol is only useful if it is adopted and understood. This requires a legal framework that defines the outcome of the draw in terms of the protocol, audited open-source implementations, and verification tools that are accessible to everybody.
Above all, it should be able to achieve the desired security properties while preserving the emotion of the traditional ceremony that, for many Spanish people since 1812, marks the beginning of the Christmas holidays.
After all, most players will still not win. But at least, with this protocol, they will be able to verify it.

\section*{Acknowledgments}
We thank SELAE for providing, upon request, the official lists of prizes from 2007 to 2012, which are not available on its website.

\bibliographystyle{quantum}
\bibliography{references}

\end{document}